\pdfoutput=1

\def\includeappendix{1}

\RequirePackage{xr-hyper}
\documentclass[acmsmall,screen,nonacm,natbib=false]{acmart}

\usepackage[capitalize]{cleveref}
\crefname{line}{Line}{Lines}
\crefname{rule}{rule}{rules}
\Crefname{rule}{Rule}{Rules}
\makeatletter
\renewcommand*{\sectionautorefname}{\S\@gobble}
\renewcommand*{\subsectionautorefname}{\S\@gobble}
\renewcommand*{\subsubsectionautorefname}{\S\@gobble}
\renewcommand*{\appendixautorefname}{\S\@gobble}
\makeatother
\crefrangelabelformat{line}{#3#1#4--#5#2#6}
\usepackage{thmtools}
\usepackage{thm-restate}
\ifdefined\newcounteralias
  \makeatletter
  \renewcommand\thmt@autorefsetup{\expandafter\def\csname\thmt@envname autorefname\expandafter\endcsname
      \expandafter{\thmt@thmname}}
  \makeatother
\fi
\usepackage{wrapfig}
\usepackage[inline,shortlabels]{enumitem}
\usepackage{mathpartir}
\usepackage{longtable}

\ifdefined\paperdraft
  \usepackage[comments]{style/comments}
\else
  \usepackage[final]{style/comments}
\fi
\usepackage{style/notation}
\usepackage{style/iris}
\usepackage{style/heaplang}
\newcommand{\Amaryllis}{\textsc{Amaryllis}}
\newcommand{\BaSL}{\textsc{BaSL}}
\newcommand{\Bluebell}{\textsc{Bluebell}}
\newcommand{\Eris}{\textsc{Eris}}
\newcommand{\Lilac}{\textsc{Lilac}}

\newcommand{\pcOL}{\textsc{pcOL}}
\newcommand{\pRHL}{\textsc{pRHL}}
\newcommand{\Tachis}{\textsc{Tachis}}
\newcommand{\Clutch}{\textsc{Clutch}}
\newcommand{\Approxis}{\textsc{Approxis}}

\newcommand{\genlogic}{\textsc{pSep}}
\newcommand{\ccmodality}{pC-modality}
\newcommand{\lilaccond}[3]{\mathsf{C}_{#1\leftarrow #2}\,#3}
\newcommand{\lilacowncond}[3]{\mathsf{C}^{\mathrm{own}}_{#1\leftarrow #2}\,#3}
\newcommand{\lilacown}[1]{\mathrm{own}\,#1}
\newcommand{\expc}[1]{\mathord{\text{\texteuro}}(#1)}
\newcommand{\errc}[1]{\expc{#1}}

\newcommand{\raeq}{=}
\newcommand{\oraorder}{\mincl}
\newcommand{\ccomb}[3]{\bigoplus\nolimits_{#1}\,#2.\;#3}
\newcommand{\ccinx}{v}
\newcommand{\directsum}[3]{\bigoplus\nolimits_{#1\sim#2}#3}
\newcommand{\DSum}{\mathsf{DSum}}
\newcommand{\assertions}[1]{\iProp(#1)}
\newcommand{\pPred}{\Type{pPred}}
\newcommand{\purefact}[1]{\ulcorner #1\urcorner}
\newcommand{\pushforward}[2]{#1_{*}#2}
\newcommand{\rulename}[1]{\textnormal{\textsc{#1}}}
\newcommand{\inferruleleft}[4][\LabTirName]{\inferrule*[LEFT={\raisebox{0.2ex}{#1{#2}}\hspace{0.6em}},vcenter]{#3}{#4}}
\newcommand{\verticalinstance}[1]{\raisebox{\dimexpr\ht\strutbox-\height\relax}{\rotatebox{90}{#1}}}
\newcounter{paperrule}
\makeatletter
\newcommand*{\paperruleautorefname}{\@gobble}
\newcommand*{\paperaxiomautorefname}{\@gobble}
\makeatother
\newcommand{\rulelabel}[2][rule]{\renewcommand{\thepaperrule}{\rulename{#2}}\refstepcounter{paperrule}\plainlabel[rule]{#1:#2}}
\newcounter{paperaxiom}
\newcommand{\axiomlabel}[2]{\renewcommand{\thepaperaxiom}{\rulename{#2}}\refstepcounter{paperaxiom}\plainlabel{ax:#1}}
\newcommand{\pcoloutcome}{\bigoplus}
\newcommand{\pcolnondet}{\mathbin{\&}}
\newcommand{\pcolsure}[1]{\lceil #1\rceil}
\newcommand{\pcolprob}[3]{\pcoloutcome\nolimits_{#1\sim #2}\,#3}

\newcommand{\pcolprecise}[1]{\operatorname{precise}(#1)}

\newcommand{\distStep}[2]{#1\mathrel{\pstep}#2}
\newcommand{\reducible}[2]{#1, #2\text{ reducible}}
\renewcommand{\fble}[1]{\lfloor #1\rfloor}

\newcommand{\appendixrefprefix}{}
\newcommand{\appendixref}[1]{\begingroup
  \renewcommand*{\appendixautorefname}{Appendix}\autoref{\appendixrefprefix#1}\endgroup}

\newcommand{\expec}[2]{\mathbb{E}_{#1}[#2]}

\newcommand{\pspdist}[1]{\dist_{#1}}
\newcommand{\pspevents}[1]{\salg_{#1}}
\newcommand{\pspas}[2]{\mathsf{AS}(#1,#2)}
\newcommand{\pcolpoints}[2]{#1\mapsto #2}

\newcommand{\pathStep}[3]{#1\mathrel{\pstep^{#2}}#3}
\newcommand{\singletonpath}[1]{[#1]}
\newcommand{\pathcons}[2]{#1\mathbin{::}#2}

\newcommand{\distrclass}{\mathcal{D}}
\newcommand{\aeall}[2]{\forall^{\text{\ae}}_{#1}\,#2.\;}

\newcommand{\indexdirac}[2]{\dirac{#1}^{#2}}

\newcommand{\cutassert}{\mathcal{C}}
\newcommand{\configStep}[3]{(#1,#2)\mathrel{\pstep}#3}
\newcommand{\flatpra}[1]{\mathsf{Flat}(#1)}
\newcommand{\updirrel}[1]{\mathsf{UI}(#1)}

\newcommand{\Vals}{\Val}
\newcommand{\States}{\State}
\newcommand{\Cfgs}{\Expr \times \State}
\newcommand{\specstep}{\mathsf{step}}
\newcommand{\SubDist}{\Dist_{\le 1}}
\newcommand{\specout}{\mathsf{out}}
\newcommand{\progpra}{\mathcal{S}}
\newcommand{\pconfigequiv}{\equiv}
\newcommand{\pconfigclass}[1]{\left[#1\right]}
\newcommand{\pconfig}{\xi}
\newcommand{\sres}{\nu}
\newcommand{\spec}[1]{\mathop{\Mapsto}#1}
\newcommand{\termpconfig}[1]{{\uparrow}#1}
\newcommand{\rwp}[3]{\textlog{rwp}\spac#1\precsim#2\spac{\left\{#3\right\}}}
\newcommand{\rwpc}[3]{\textlog{rwp}\spac#1\precsim#2\spac{\left\{#3\right\}}}

\newcommand{\shufflequicksort}{\mathsf{shuffle\_quicksort}}

\newcommand{\qsshuffle}{\mathsf{shuffle}}

\newcommand{\qsarray}[2]{#1\mapsto_{*}#2}
\newcommand{\qsperms}[1]{\mathsf{Perm}(#1)}

\newcommand{\qssortlist}[1]{\mathsf{sort}(#1)}

\newcommand{\Coupl}{\textsc{Coupl}}

\newcommand{\couplsteps}{\mathrel{\twoheadrightarrow_{s}}}

\newcommand{\couplsupport}[1]{\mathsf{Supp}(#1)}

\newcommand{\couplpure}{\mathrel{\longrightarrow_{\mathsf{pure}}}}
\newcommand{\couplhead}{\mathrel{\longrightarrow_{\mathsf{head}}}}
\newcommand{\couplpick}[3]{\mathsf{if}\ #1\ \mathsf{then}\ #2\ \mathsf{else}\ #3}

\newcommand{\couplsample}[1]{\langprim{sample}(#1)}
\newcommand{\coupldiscrete}[1]{\langprim{sampleDiscrete}(#1)}
\newcommand{\Sample}[1]{\langprim{Sample}(#1)}
\newcommand{\couplfree}[1]{\langprim{free}(#1)}
\newcommand{\couplpt}[3]{#1\mapsto_{#2}#3}

\newcommand{\couplrec}[3]{\langkw{rec}\ #1\,#2.\,#3}
\newcommand{\couplrecv}[3]{\langkw{rec}_{\valForm}\ #1\,#2.\,#3}

\newcommand{\arwp}[3]{\textlog{rwp}^{\mathsf{err}}\spac#1\precsim#2\spac{\left\{#3\right\}}}
\newcommand{\awp}[2]{\wpre{#1}[\mathsf{err}]{#2}}

\newcommand{\couplread}[1]{!#1}
\newcommand{\couplwrite}[2]{#1\leftarrow #2}
\newcommand{\couplheapget}[2]{#1(#2)}
\newcommand{\couplheapset}[3]{#1[#2\mapsto #3]}

\newcommand{\couplsubst}[3]{#1[#2/#3]}
\newcommand{\couplbinop}[3]{#1\mathbin{#2}#3}
\newcommand{\couplevalop}[3]{\mathsf{eval}(#1,#2,#3)}

\newcommand{\lilacexpect}[1]{\mathbb{E}[#1]}
\newcommand{\lilacrealexpect}[2]{\mathsf{E}_{\mathrm{int}}[#1]=#2}
\newcommand{\pcollocal}[2]{\mathsf{Local}_{#2}(#1)}
\newcommand{\pcolupclosed}[1]{\mathsf{UpwardClosed}(#1)}
\newcommand{\baslcond}[4]{#1\leftarrow #2\sim #3\mid #4}
\newcommand{\basllikelihood}[1]{\mathsf{L}(#1)}
\newcommand{\baslown}[1]{\mathsf{own}(#1)}

\newcommand{\bluebellcond}[3]{\mathsf{C}_{#1}\,#2.\,#3}
\newcommand{\bluebellsure}[2]{\lceil #1\langle #2\rangle\rceil}
\newcommand{\bluebellhalve}[2]{\mathsf{H}_{#1}(#2)}
\newcommand{\bluebellhalfclosed}[2]{\mathsf{HalfClosed}_{#2}(#1)}

\AtBeginDocument{}
 
\usepackage[datamodel=acmdatamodel,style=acmnumeric]{biblatex}
\setcopyright{none}
 \ifdefined\includeappendix
\else
  \renewcommand{\appendixrefprefix}{supp-}
\fi

\begin{document}
\title{Probabilistic Resource Algebras}
\author[J. Lohse]{Janine Lohse}
\affiliation{
  \institution{MPI-SWS}
  \country{Germany}
}

\author[P. Liu]{Puming Liu}
\affiliation{
  \institution{NYU Shanghai}
  \country{China}
}

\author[D. Dreyer]{Derek Dreyer}
\affiliation{
  \institution{MPI-SWS}
  \country{Germany}
}

\author[D. Garg]{Deepak Garg}
\affiliation{
  \institution{MPI-SWS}
  \country{Germany}
}

\author[E. D'Osualdo]{Emanuele D'Osualdo}
\affiliation{
  \institution{University of Konstanz}
  \country{Germany}
}

\begin{abstract} 
Probabilistic separation logics extend separation logics with a variety of reasoning mechanisms, including couplings, conditioning modalities, and credit-based reasoning about error bounds and expected cost. Despite their differences, there is a key structural similarity that is shared across many of these mechanisms: they decompose resources among probabilistic branches. However, their models and reasoning rules vary substantially, making it difficult to identify reusable principles or combine mechanisms from different logics.

To provide a common foundation, we introduce \emph{probabilistic resource algebras} (pRAs), an algebraic foundation for probabilistic resource decomposition, and use them as the basis for a generic separation logic \genlogic\ that features a general \textit{probabilistic combination modality.} The rules of \genlogic\ are proved once and for all, and reused across all pRA instances. This common foundation lets us derive rules previously proved separately in concrete models: we provide instances capturing key probabilistic reasoning principles of \Amaryllis, \BaSL, \Bluebell, \Eris, \Lilac, \pcOL, \Tachis\ and relational couplings. The pRA framework also lets us combine reasoning mechanisms by taking products of pRAs, which we demonstrate by introducing a logic that supports both a conditioning modality and credit-based reasoning about expected cost.
 \end{abstract}
\authorsaddresses{}\maketitle

\section{Introduction}
\label{sec:intro}

Recent advances in probabilistic verification have given rise to a diverse family of \textit{probabilistic separation logics}. Their reasoning mechanisms include: \emph{credits} that support modular reasoning about error bounds or expected cost \cite{eris, approxis, tachis}, \emph{couplings} for relational probabilistic reasoning \cite{prhl, bluebell, clutch}, and modalities for probabilistic \emph{conditioning} \cite{lilac, pcol, amaryllis}.

Despite their differences, there is a key structural similarity shared by many of these logics: on top of their separation logic structure, they add a mechanism for \textit{decomposing resources among probabilistic branches}. For example, \Eris's error credits can be distributed after each probabilistic event in an expectation-preserving way; conditioning modalities decompose the current probability space along a random variable.

However, the precise relation between these mechanisms remains unclear to this day. Their concrete models vary greatly, even among modalities that share the same name; and when comparing the rules provided in the original papers, there is no clear common base.

Fortunately, there is a precedent for a common foundation of separation logics: \textit{resource algebras} \cite{iris} abstract from concrete resource models by specifying algebraic laws that support the standard reasoning principles of separation logic. This allows the core separation logic rules to be established once and for all, and reused across different models. Most probabilistic separation logics are already defined using (variants of) resource algebras to account for ownership reasoning. This begs the question: is there a similar foundation that additionally captures the probabilistic logic structure? 

In this paper, we answer this question by proposing the notion of a \textit{Probabilistic Resource Algebra} (pRA): an algebraic structure that captures the general properties of mechanisms that allow us to decompose probabilistic resources. We provide pRA instances capturing key probabilistic reasoning principles of \Amaryllis~ \cite{amaryllis}, \BaSL~ \cite{basl}, \Bluebell~ \cite{bluebell}, \Eris~ \cite{eris}, \Lilac~ \cite{lilac}, \pcOL~\cite{pcol}, \Tachis~ \cite{tachis}, and probabilistic relational couplings \cite{prhl}.

On top of the pRA notion, we build a generic logic framework \textbf{\genlogic} that features a general \textit{probabilistic combination modality} (\ccmodality) together with a collection of standard structural rules. With the framework, key reasoning principles of the logics listed above can be \textit{derived} from standard rules of the \ccmodality. For example, in the \Eris~ instance, the \ccmodality~allows distributing error credits in an expectation-preserving way; in the \pcOL~ instance, the \ccmodality~turns into the outcome conjunction.

Our pRA framework offers the following advantages for probabilistic separation logics:
\begin{itemize}
  \item \textbf{Reusability}. Many generic rules can be proven sound once for \genlogic~ instead of needing separate proofs for every instance (see \autoref{sec:overview-bayes} and \autoref{sec:lifting-template} for examples).
  \item \textbf{Combining probabilistic separation logics.} \Amaryllis~ and \Tachis~ follow fundamentally different approaches; nevertheless, combining their reasoning mechanisms opens up new applications that neither logic could handle individually. With the pRA framework, this combination is straightforward---we instantiate \genlogic~ with the product of \Amaryllis's pRA and \Tachis' expected time credits pRA, and we obtain a \ccmodality~that supports both conditioning and expected time credit distribution (\autoref{sec:amaryllis-tachis}).
  \item \textbf{Discovering new rules in existing logics.} Thanks to the common generic structure, the pRA framework allows us to \textit{translate} useful rules from one logic into another. \autoref{sec:instance-overview} contains an overview of new rules we discovered in existing logics. 
  \item \textbf{Mechanization and generic proof mode.} 
  The framework is mechanized in both Lean and Rocq. We instantiate the Iris Proof Mode \cite{proofmode} of both Iris-Rocq and Iris-Lean \cite{irislean} and extend them to automate common reasoning patterns in \genlogic-based logics.  
\end{itemize}

\paragraph{Limitations and future work.} Not all probabilistic reasoning mechanisms are covered by the pRA framework. In particular, we cannot provide an instance modeling Clutch's presampling tapes \cite{clutch}.
Moreover, although most probabilistic rules for our instances can be derived in \genlogic, there are still rules that require a proof in the model (see \autoref{sec:instance-overview} for an overview). 

\textit{Step-Indexing.} Iris generalizes resource algebras to a step-indexed notion of a \textit{camera}. We do not consider step-indexed resources in this paper. Therefore, while our instances for \Eris\ and \Tachis\ capture the rules for Error Credits and Expected Time Credits and their standard program logic rules, our instances do not recover the full logics that also support Iris's higher-order ghost state. In the future, it would be interesting to generalize the pRA notion to step-indexed \textit{probabilistic cameras} to overcome this limitation.
 \section{Overview}
\label{sec:overview}
We illustrate the key ideas behind probabilistic resource algebras through two examples: \textit{error credits} from \Eris~\cite{eris} and the \textit{outcome conjunction} from Probabilistic Concurrent Outcome Logic (\pcOL) \cite{pcol}. We first review these mechanisms, then show how both fit a common algebraic structure.

\textbf{\Eris.} \Eris\ is a logic for reasoning about error bounds of probabilistic programs. Its key idea is to express the allowed error probability $\varepsilon$ using a resource, error credits $\errc{\varepsilon}$ that can be \textit{spent} to pay for error cases. More concretely, establishing an \Eris\ Hoare Triple $\hoare{\errc{\varepsilon}}{\expr}{\val.~ \Phi(\val)}$ implies that the probability that the program $\expr$ crashes, or terminates in a value that violates the \textit{postcondition} $\Phi$, is at most $\varepsilon$. Below is a selection of rules for error credits:
\vspace{0.1cm}
\[
\inferrule*[lab={credit-split}]
    {}
    {\rulelabel{credit-split}
      \errc{\varepsilon_1+\varepsilon_2}
      \provesIff\errc{\varepsilon_1}*\errc{\varepsilon_2}}
  \quad
  \inferrule*[lab={credit-weaken}]
    {\varepsilon\leq\varepsilon'}
    {\rulelabel{credit-weaken}
      \errc{\varepsilon'}\proves\errc{\varepsilon}}
  \quad
\inferrule*[lab={flip-exp}]
    {0<p<1}
    {\rulelabel{flip-exp}
      \hoare{\errc{\expec{\Ber{p}}{r}}}
        {\sample(p)}{v.\ \errc{r(v)} \land \purefact{r(v) < 1} }} 
\]
\autoref{rule:credit-split} allows us to split the error budget, such that some of it can be used for one program part and some for another. \autoref{rule:credit-weaken} allows discarding credits.

\autoref{rule:flip-exp} allows us to distribute credits in an expectation-preserving way: if the error probability is at most $r(1)$ if the flip turns out true, and at most $r(0)$ if the flip turns out false, the total error for a flip with bias $p$ is at most $p \cdot r(1) + (1-p) \cdot r(0) = \expec{\Ber{p}}{r}$. Here, $\Ber{p}$ is the Bernoulli distribution that assigns probability $p$ to $1$ and probability $(1-p)$ to $0$. If we have accumulated a full error credit after that (\ie can pay for an error probability of 1), we are done: the postcondition gives falsity.

\textbf{\pcOL.} \pcOL\ is a logic for verifying the outcome distributions of randomized concurrent programs. For that, \pcOL\ features distribution assertions $\distAs{x}{\dist}$ which state that the variable $x$ is distributed as $\dist$. For example, $\distAs{x}{\Ber{p}}$ describes a coin flip stored in $x$: $x$ is $1$ with probability $p$ and $0$ otherwise. \pcOL's separating conjunction expresses \textit{probabilistic independence}: $(\distAs{x}{\Ber{1/2}}) * (\distAs{y}{\Ber{1/2}})$ expresses that fixing $x$ does not give any information about $y$ and vice versa. This interpretation of $*$ was first proposed by PSL \cite{psl}.

On top of the separation logic structure, \pcOL\ features a modality for probabilistic case distinction: the \textit{outcome conjunction} $\ccomb{\dist}{v}{\Phi(v)}$, which decomposes a probability space into disjoint branches of weights $\dist(v)$, with $\Phi(v)$ holding in branch $v$. Here, $v$ is a logical branch index. For example, if $\distAs{x}{\Ber{p}}$, one can use the outcome conjunction to reason separately about the cases for $x=1$ and $x=0$, using the following key entailment for introducing a case distinction on $x$:
\[
  \distAs{x}{\Ber{p}} \provesIff
  \directsum{v}{\Ber{p}}{\sure{\pcolpoints{x}{v}}},
\]
where $\sure{\pcolpoints{x}{v}}$ means that $x$ points to $v$ with probability 1.

\subsection{Probabilistic Resource Algebras: Ordered Resource Algebras with a Weighted Sum} \label{sec:wsum}

Both \Eris\ and \pcOL\ are separation logics---despite their different interpretations of $*$, they share all standard separation logic laws e.g. associativity and commutativity of the separating conjunction. This shared structure is captured by the notion of an \textit{Ordered Resource Algebra (ORA)}  \footnote{A very similar definition is the \textit{Kripke Resource Monoid} (KRM) \cite{kripkemonoid}. Compared to ORAs, they have a partial operation instead of a validity predicate and do not feature a persistent core. An ORA can always be translated into a KRM and vice versa, preserving the same BI logic.} \cite{mosel}.

An ORA is an algebraic structure that captures structural properties of separation logics: An associative and commutative \textit{composition operation} $\mop$ denotes how to compose the information of two resources; a pre-order $\oraorder$ establishes the notion of weakening of the logic: $a \oraorder b$ denotes that resource $b$ contains at least as much information as $a$. Those two ingredients together give a general definition for the separating conjunction: $P * Q$ holds on a resource $a$ if $a$ can be decomposed into $b \mop c \oraorder a$, such that $b$ satisfies $P$ and $c$ satisfies $Q$. 

Most probabilistic separation logics are already modelled using ORAs or other compatible algebraic structures. For example, \Eris's \text{Error Credits} \cite{eris} form an ORA by instantiating the resource composition with addition and $\oraorder$ with $\leq$. That gives \Eris's rules $\autoref{rule:credit-split}$ and $\autoref{rule:credit-weaken}$, respectively. In \pcOL, the resource composition is instantiated by an \textit{independent product} that combines the information from two independent probability spaces; the pre-order $\oraorder$ is instantiated with the \textit{extension order on probability spaces}: a relation denoting that one probability space contains at least as much information as another.

Formulating the logic's model as an ORA immediately establishes all standard separation logic rules for the chosen interpretation of the separating conjunction. However, the ORA structure does not cover the various probabilistic reasoning mechanisms that probabilistic separation logics add on top: Mechanisms like distributing error credits in an expectation-preserving way, or doing a case distinction with the outcome conjunction, are currently modelled in an ad hoc fashion.

Our key observation is that error credits, the outcome conjunction, and many other probabilistic reasoning mechanisms share a common structure: \textit{decomposing resources among probabilistic branches}. We identify and formalize this  structure with our new notion of \textit{probabilistic resource algebras} (or \emph{pRAs} for short): ORAs that feature an additional, well-behaved operation for probabilistic resource composition.

In the following, we present a discrete specialization of the pRA framework. The full framework (\autoref{sec:full-framework}) is parametric in the distribution class and in particular also covers continuous distributions.

Given an ORA $M$, the central new operation of our pRAs is a \textit{weighted sum}: $$\wsumfn : \forall A.~ \Dist(A) \to (A \to \monoid) \to \monoid$$ The weighted sum takes a distribution $\dist$ and a function $\kernel$ that gives a resource for each outcome of the distribution, and combines them into one resource $\wsum{\dist}{\kernel}$. The weighted sum operation must be well-behaved: Its algebraic axioms are provided later in \autoref{sec:full-framework}, \autoref{fig:general-pra-axioms}.

The weighted sum induces a new general modality, analogous to how the $\mop$ operation induces the separating conjunction. We call this modality the \textit{probabilistic combination modality} (\ccmodality).

\begin{definition}[Probabilistic Combination Modality]
\label{def:cc}
\[
  \bigl(\ccomb{\dist}{\ccinx}{\pred(\ccinx)}\bigr)(a)\is
  \exists\kernel:A\to M.\ \wsum{\dist}{\kernel}\oraorder a
  \land\forall \ccinx\in\supp(\dist).\ \pred(\ccinx)(\kernel(\ccinx)).
\]
\end{definition}

$\ccomb{\dist}{\ccinx}{\pred(\ccinx)}$ holds on a resource $a$ if it is possible to \textit{decompose} $a$ along $\dist$, such that each piece $\kernel(\ccinx)$ satisfies the corresponding predicate $\pred(\ccinx)$. Outcomes $\ccinx$ of $\dist$ that have probability 0 (\ie not in $\supp(\dist)$) are ignored. For example, in the error credits pRA, the weighted sum computes the \textit{expected value}: $\wsum{\dist}{\kernel} = \expec{\dist}{\kernel} = \sum_{\ccinx \in \supp(\dist)} \kernel(\ccinx) \dist(\ccinx)$ and the corresponding \ccmodality\ thus allows decomposing error credits in an expectation-preserving way: $\expc{\expec{\dist}{\kernel}} \provesIff \ccomb{\dist}{\ccinx}{\expc{\kernel(\ccinx)}}$.

For another pRA example, consider the \pcOL\ pRA instance. \pcOL's model uses \textit{probability spaces} $(\Outcomes, \salg, \dist)$ to denote partial information about probabilities: instead of giving probability to every individual outcome in the outcome space $\Outcomes$, a probability space gives probabilities to sets of outcomes (\emph{events} $\event \in \salg$ for $\salg \subseteq 2^{\Outcomes}$). The probability $\dist(\event)$ of an event $\event$ reflects the probability that the outcome lies within $\event$.

Using probability spaces as the model, the \pcOL\ weighted sum is instantiated with the \textit{direct sum} \cite{directsum} that computes a weighted combination of probability spaces  with disjoint outcome spaces. The direct sum of $\psp_i=(\Outcomes_i,\salg_i,\dist_i)$ along a distribution $\distB$ is defined as $\mathsf{DSum}(\distB, \psp_i) =  (\Outcomes,\salg,\dist)$, where 
\[
  \Outcomes=\biguplus\nolimits_{i\in I}\Outcomes_i
  \quad
  \salg\is\{\event\subseteq\Outcomes\mid
    \forall i\in I.\ \event\cap\Outcomes_i\in\salg_i\}
  \quad
  \dist(\event)\is\sum\nolimits_{i\in I}\distB(i)\dist_i(\event\cap\Outcomes_i).
  \]
Intuitively, $\psp_i$ gives the probabilities for the case that the outcome lies within $\Outcomes_i$. Additionally, the probability of the outcome lying within $\Outcomes_i$ is given by $\distB(i)$. The direct sum then combines this information into one probability space.

The direct sum is only defined if the outcome spaces are disjoint. Partiality is handled in the ORA framework using a \textit{validity predicate} $\mval$ that denotes which resources are considered valid---invalid resources are then ignored by the logic. We can therefore totalize the weighted sum operation by defining $\wsumfn$ to be a designated invalid element $\mundef$ when applied to non-disjoint probability spaces. The induced \ccmodality\ is then \pcOL's \textit{outcome conjunction}. 

\subsection{\genlogic\ by Example: A Simple Program Logic with Error Credits} \label{sec:eris-mini}

\genlogic\ is a general logic framework for all pRA instances: It provides key structural rules that are sound for every instance. \genlogic\ is built on a small set of generic primitive rules for introducing and eliminating the \ccmodality, for the interaction of the \ccmodality\ with the other connectives, and for combining pC-modalities. We will introduce those rules in the following one by one, each together with a concrete application.

In this section, we illustrate \genlogic\ by deriving a simple program logic with error credits for functional programs. The construction we present here supports \Eris-style reasoning about error bounds \cite{eris}, but does not recover all of \Eris\ (no invariants or step-indexing, no ghost state other than error credits). We will later extend this for other resources and state (\autoref{sec:lifting-template}).

In the previous section, we have seen that error credits form a pRA, and that the induced \ccmodality\ allows decomposing credits in an expectation-preserving way. To construct a program logic with error credits, we need to define Hoare triples such that the key rule \autoref{rule:flip-exp} and the standard program logic rules are sound. We define Hoare triples on top of a \textit{weakest precondition modality} $\hoare{P}{e}{Q} \eqdef P \proves \wpre{e}{Q}$.

We \textit{derive} the weakest precondition using \genlogic, following the Iris methodology \cite{iris3}. For that, assume the language comes with a small-step function $\distStep{}{} : \Expr \pfn \Dist(\Expr)$ denoting, for each expression, the distribution of successor expressions (for example $\distStep{\sample(p)}{\Ber{p}}$). After each step, the error credits can be distributed in an expectation-preserving way: this can be expressed by the \ccmodality. The weakest precondition is then the greatest fixpoint \footnote{The choice between the greatest and least fixpoint is a tradeoff: the least fixpoint will result in a total correctness logic that can only establish results for terminating programs; the greatest fixpoint leads to a partial correctness logic and is chosen here such that we can support almost-surely terminating programs. The fixpoint is well-defined because wp is monotone (due to \autoref{rule:pC-mono}) and the recursive call is in a positive position.} of the following equation:
\[
  \wpre{e}{\Phi}\is\expc{1}\lor
  \begin{cases}
    \Phi(e) & e\in\Val\\
    \exists \dist.~\purefact{\distStep{e}{\dist}} *
      \ccomb{\dist}{e'}{\wpre{e'}{\Phi}} & e\notin\Val.
  \end{cases}
\]
If we own one error credit, we are done. Otherwise, if we have terminated with a value, that value must satisfy the postcondition. For a nonvalue expression, it must take a step to some distribution of successors. The \ccmodality\ then distributes the available credit among its possible successors. For each possible branch, we then continue the verification of the successor expression.

Compared to \Eris, our wp follows a similar structure, but they encode the credit distribution mechanism directly using pure assertions. Reformulating the wp using the \ccmodality\ reveals that their logic rests on the same fundamental concept as all pRAs. This common foundation allows us to derive their program logic rules from the generic rules of \genlogic, as we show next.

\textbf{Proving Flip-Exp} For the proof of \autoref{rule:flip-exp}, recall the credit decomposition rule $\errc{\expec{\dist}{\kernel}} \proves \ccomb{\dist}{v}{\errc{\kernel(v)}}$. This rule is the credit specialization of the generic introduction rule for the \ccmodality\ \autoref{rule:pC-intro} below. Here, the general ownership predicate $\ownM{a}$ holds on a resource $b$ if $a\oraorder b$. In the credit pRA, $\expc{\epsilon} \eqdef \ownM{\epsilon}$. The proof of \autoref{rule:flip-exp} then proceeds using the monotonicity of the \ccmodality, expressed in \autoref{rule:pC-mono}.
\begin{mathpar}
  \inferrule*[lab=pC-intro]{}
    {\rulelabel{pC-intro}\ownM{\wsum{\dist}{\kernel}}\proves
      \ccomb{\dist}{\ccinx}{\ownM{\kernel(\ccinx)}}.}
  \and
  {
  \inferrule*[lab=pC-mono]
    {\forall\ccinx\in\supp(\dist).\ \Phi(\ccinx)\proves\Psi(\ccinx)}
    {\rulelabel{pC-mono}\ccomb{\dist}{\ccinx}{\Phi(\ccinx)}\proves
      \ccomb{\dist}{\ccinx}{\Psi(\ccinx)}}}
\end{mathpar}
Using those two generic \genlogic\ laws, the derivation of \autoref{rule:flip-exp} is short and simple:
\[
\begin{alignedat}{2}
  \errc{\expec{\Ber{p}}{r}}
  &\proves \ccomb{\Ber{p}}{b}{\errc{r(b)}} &&\;\text{(\autoref{rule:pC-intro})}\\
  &\proves\ccomb{\Ber{p}}{b}{\wpre{b}{v.\ \errc{r(v)}}} \qquad
    &&\;\text{(\autoref{rule:pC-mono}, value case of wp)}\\
  &\proves\wpre{\sample(p)}{v.\ \errc{r(v)}}
    &&\;\text{(wp definition, with } \distStep{\sample(p)}{\Ber{p}}). \qed
\end{alignedat} 
\]

\textbf{Wp rules for deterministic steps.} For establishing the standard wp rules for deterministic steps, like the if rule $\wpre{e_1}{\Phi} \proves \wpre{\ITE{\True}{e_1}{e_2}}{\Phi}$, we need another generic \genlogic\ rule which states that decomposition into a single branch leaves the assertion unchanged:
\begin{mathpar}
  \inferruleleft{pC-Dirac}{}
    {\rulelabel{pC-Dirac}\ccomb{\dirac{i}}{j}{\Phi(j)}\provesIff\Phi(i).}
\end{mathpar}
The \textit{Dirac distribution} $\dirac{i}$ assigns probability one to $i$ and zero to every other outcome. Since deterministic expressions always step to Dirac distributions (\ie $\distStep{(\ITE{\True}{e_1}{e_2})}{\dirac{e_1}}$), the \ccmodality\ has no effect on them, and we can remove it using \autoref{rule:pC-Dirac}.

\textbf{The frame rule.} \autoref{rule:wp-frame} is a key standard rule for modular program verification:
\[
  \inferruleleft{wp-frame}{}
    {\rulelabel{wp-frame}\wpre{e}{\Phi}\sepand R
      \proves\wpre{e}{v.\ \Phi(v)\sepand R}.}
\]
 To derive the frame rule in \genlogic, we need to push $R$ into the \ccmodality\ at each program step. \autoref{rule:pC-frame} allows us to do that:\footnote{In some pRA instances, not including Error Credits or pcOL, this rule has a side condition on $R$. For the general formulation, see \autoref{sec:full-framework}.}
\[
  \inferruleleft{pC-frame}{}
    {\rulelabel{pC-frame}R\sepand\bigl(\ccomb{\dist}{i}{\Psi(i)}\bigr)
      \proves\ccomb{\dist}{i}{\bigl(R\sepand\Psi(i)\bigr)}.}
\]
The proof of \autoref{rule:wp-frame} proceeds by coinduction. In the step case, \autoref{rule:pC-frame} pushes $R$ into each successor branch. Applying \autoref{rule:pC-mono} and the coinduction hypothesis then establishes the weakest precondition with postcondition $\Phi(v)\sepand R$ in every branch.
\\
\\
\textbf{Adequacy.} It remains to show that proving a weakest precondition indeed implies the desired error bound: If $\errc{\varepsilon} \proves \wpre{e}{\purefact{\phi}}$, then the probability of returning a value that violates $\phi$ or getting stuck is at most $\varepsilon$. 

Adequacy is a meta-level theorem---however, \genlogic's generic rules are still helpful for the proof! More specifically, we will prove adequacy via the following \genlogic\ lemma:
\begin{lemma}[Adequacy helper for error credits]
\label{lem:generic-adequacy-mini}
If $\pathStep{e}{n}{\dist}$, then
\[
  \wpre{e}{\Phi}\proves
    \ccomb{\dist}{\pi}{\expc{1}\lor 
    \begin{cases}
      \Phi(e_\pi) & \text{if } e_\pi \in \Val \\
      e_\pi~ \mathsf{ reducible} & \text{else} \\
    \end{cases} }
\]
\end{lemma}
Here, $\pathStep{e}{n}{\dist}$ means that the distribution of the possible execution paths after at most $n$ steps is $\dist$. We denote the last expression of an execution path $\pi$ with $\expr_\pi$. An $e$ is \textit{reducible} if $\exists \dist.~ \distStep{\expr}{\dist}$.

The adequacy helper states that if we can establish a wp for a program $e$, that means it is possible to distribute the credits among all possible execution paths, such that for each path, we either have one error credit, still have not finished evaluating, or the postcondition holds. Adequacy is a direct consequence of \autoref{lem:generic-adequacy-mini}:
For any number of steps \(n\), the helper ensures that every path that gets stuck or ends with a value violating \(\Phi\) receives at least one error credit. Since the expected credit is bounded by the initial \(\varepsilon\), the probability of such a failure within \(n\) steps is at most \(\varepsilon\). Every failure occurs after finitely many steps; thus the probability of ever encountering a failure is also at most \(\varepsilon\).

To prove \autoref{lem:generic-adequacy-mini}, we need to merge subsequent error credit decompositions into one. Intuitively, two subsequent resource decompositions along two distributions should be equivalent to one decomposition along both of them: This principle is captured by the generic \autoref{rule:pC-fuse}, which is the key rule for the proof of \autoref{lem:generic-adequacy-mini}.
\begin{mathpar}
  \inferruleleft{pC-fuse}{}
    {\rulelabel{pC-fuse}\ccomb{\dist}{i}{\ccomb{\kernel(i)}{j}{\Phi(i,j)}}
      \provesIff\ccomb{\dist\fuse\kernel}{(i,j)}{\Phi(i,j)}.}
\end{mathpar}
For $\dist:\Dist(A)$ and $\kernel:A\to\Dist(B)$, their \textit{fusion} is defined by
$(\dist\fuse\kernel)(i,j)\is\dist(i)\kernel(i)(j)$.

After fusing, the index of the \ccmodality\ is always a distribution over pairs. However, the concrete names of the branches are irrelevant; only the probabilities matter---we can always rename them, \ie in this case, we can change the nested pairs with expressions to paths of these expressions using the generic \autoref{rule:pC-reindex}:
\[
  \inferruleleft{pC-reindex}{}
    {f \text{ injective} \implies \rulelabel{pC-reindex}\ccomb{\pushforward{f}{\dist}}{j}{\Phi(j)}\proves
      \ccomb{\dist}{i}{\Phi(f(i))}}
\]
where the \textit{pushforward} of $f$ along $\dist$ is defined as $(\pushforward{f}{\dist})(j)\is\sum_{i\in A:\,f(i)=j}\dist(i)$. \autoref{rule:pC-reindex} renames the branch index using an injective function $f$.

 The proof of \autoref{lem:generic-adequacy-mini} can be done entirely in \genlogic. In addition to \autoref{rule:pC-fuse} and \autoref{rule:pC-reindex}, it also requires \autoref{rule:pC-mono}, \autoref{rule:pC-intro}, and \autoref{rule:pC-Dirac}. The details can be found in the Rocq development. 
 We will see later that the concepts here are in fact not specific to \Eris : In \autoref{sec:lifting-template}, we generalize the wp and \autoref{lem:generic-adequacy-mini} to generic constructions shared by \Eris, \Tachis\ and our coupling instance.

\colorlet{sure}{blue}
\subsection{\genlogic\ by Example: Deriving a Rule of \pcOL's Outcome Conjunction}
\label{sec:pcol-overview}

In this section, we illustrate \genlogic\ on a very different instance: The same logic that allows us to derive error credit rules also allows us to derive rules for \pcOL's outcome conjunction. In addition to deriving existing rules, we also discover new \pcOL\ rules through the pRA framework that were not presented in the original paper.

More specifically, we show that if an upwards-closed memory predicate $\Phi$ (\eg $x \mapsto 3 \lor y \mapsto 5$) holds with probability 1  in each branch of the outcome conjunction, $\Phi$ holds in general \footnote{\pcOL\ proves this law for all \textit{precise} assertions (assertions equivalent to $\ownM{a}$ for some $a$). Although \pcOL\ states that almost-sure assertions are always precise, this is not true in general: A counterexample is $\Phi\is(\pcolpoints{x}{0})\lor(\pcolpoints{y}{0})$. Our derivation does not require precision. }:
\begin{equation}
  \label{eq:pcol-as-collapse}
  \ccomb{\dist}{i}{\sure{\Phi}}\proves\sure{\Phi}.
\end{equation}
Upwards-closure means that if $\Phi$ holds, it remains true when extending the memory with new variables. \pcOL's almost-sure assertion $\sure{\Phi}$ can be encoded in \genlogic\ as follows:
\[
  \begin{aligned}
    \pspas{\psp}{\Phi}\is
      \{\outcome\mid\Phi(\outcome)\}\in\pspevents{\psp} 
      \land\pspdist{\psp}(\{\outcome\mid\Phi(\outcome)\})=1 \qquad
    \sure{\Phi}\is\exists\psp.\
      \purefact{\pspas{\psp}{\Phi}}\sepand\ownM{\psp}.
  \end{aligned}
\]

$\sure{\Phi}$ states that we own a probability space in which $\Phi$ has probability 1. Unfolding this almost-sure assertion in our assumption $\ccomb{\dist}{i}{\sure{\Phi}}$ exposes an existential below a \ccmodality. We assemble the existential witnesses into a function mapping each branch index to the witness for that branch, using the generic skolemization rule \autoref{rule:pC-skolem}. This gives us a family $\psp_i$ and $\ccomb{\dist}{i}{\purefact{\pspas{\psp_i}{\Phi}}\sepand\ownM{\psp_i}}$. Then, the pure propositions are extracted using \autoref{rule:pC-pure}:
\begin{mathpar}
  \inferrule*[lab=pC-skolem]{}
    {\rulelabel{pC-skolem}\ccomb{\dist}{i}{\exists x.\ \Phi(x,i)}
      \provesIff\exists f.\ \ccomb{\dist}{i}{\Phi(f(i),i)}.}
  \and
  \inferrule*[lab=pC-pure]{}
    {\rulelabel{pC-pure}\ccomb{\dist}{i}{\purefact{\phi(i)}}\proves
      \purefact{\forall i\in\supp(\dist).\ \phi(i)}.}
\end{mathpar}
We show two entailments using our assumption: 
\[
  \begin{aligned}
    &\ccomb{\dist}{i}{\bigl(\purefact{\pspas{\psp_i}{\Phi}}\sepand\ownM{\psp_i}\bigr)}
    \proves\purefact{\forall i\in\supp(\dist).\ \pspas{\psp_i}{\Phi}}
      &&\text{(\autoref{rule:pC-mono}, \autoref{rule:pC-pure})}\\
    &\ccomb{\dist}{i}{\bigl(\purefact{\pspas{\psp_i}{\Phi}}\sepand\ownM{\psp_i}\bigr)}
    \proves\ccomb{\dist}{i}{\ownM{\psp_i}}
      &&\text{(\autoref{rule:pC-mono})}.
  \end{aligned}
\]

We can obtain the conclusions from both entailments at once, using the standard separation logic law $\purefact{\varphi} \land P \proves \purefact{\varphi} * P$ (a pure fact never consumes resources).

It remains to combine the branchwise ownership into global ownership. One might expect to obtain ownership of the weighted sum of the $\psp_i$. However, the spaces $\psp_i$ need not be the resources used in the decomposition: ownership only specifies a lower bound on the information available in each branch. The decomposition may use more informative spaces $\psp'_i$, with $\psp_i \oraorder \psp'_i$.
This distinction matters for pcOL because the direct sum, which underlies the \pcOL\ $\wsumfn$, requires disjoint outcome spaces. The spaces $\psp'_i$ used in the decomposition satisfy this requirement, but weakening them to $\psp_i$ can forget which outcomes are excluded in each branch. Their outcome spaces can therefore overlap, making their direct sum invalid. The general elimination rule below preserves the more informative spaces: it provides extensions of the $\psp_i$ whose $\wsumfn$ we can own.
\begin{mathpar}
  \inferruleleft{pC-elim}{}
    {\rulelabel{pC-elim}\ccomb{\dist}{i}{\ownM{\kernel(i)}}\proves
      \exists\kernel'.\
      \purefact{\forall i\in\supp(\dist).\ \kernel(i)\oraorder\kernel'(i)}
      \sepand\ownM{\wsum{\dist}{\kernel'}}.}
\end{mathpar}
Using \autoref{rule:pC-elim}, we can finish the proof by instantiating the existential of $\sure{\Phi}$ with the obtained $\wsum{\dist}{\kernel'}$, and discharging the pure obligation with a standard measure theory argument.

The rules \autoref{rule:pC-skolem}, \autoref{rule:pC-pure}, and \autoref{rule:pC-fuse} are \textit{not} part of the presented rule set for the outcome conjunction in \pcOL. We discover them as additional \pcOL\ rules through the pRA framework. Those rules are generally useful: the next section includes another example showcasing \autoref{rule:pC-fuse}.

\subsection{Reusing Derivations Across Logics: A Rule for Swapping pC-modalities}
\label{sec:overview-bayes}

In this section, we will illustrate the reusability of \genlogic\ by taking a reasoning pattern from the \Bluebell\ logic and generalizing it to a \textit{derived} \genlogic\ rule, thus making it available to other logics.

In \Bluebell's Markov blanket case study, the key reasoning step can be expressed as the following \genlogic\ rule, which swaps two pC-modalities and computes the new probabilities using Bayes' law.
\[
  \inferruleleft{pC-swap}{}
    {\rulelabel{pC-swap}\ccomb{\dist}{i}{\ccomb{\kernel(i)}{j}{\Phi(i,j)}}
      \provesIff
      \ccomb{\distB}{j}{\ccomb{\kernel'(j)}{i}{\Phi(i,j)}}.}
\]
Here, $\distB(j)$ is the total probability of all branches whose second component is $j$: $\distB(j)\is\sum_{i\in A}\dist(i) \cdot \kernel(i)(j)$. Within that case, $\kernel'(j)(i)$ specifies the share belonging to $i$: $\kernel'(j)(i) \is (\dist(i) \cdot \kernel(i)(j))/\distB(j)$. Now, we can express the probability of a pair $(i,j)$ either by first applying $\dist(i)$ and then $\kernel(i)(j)$, or by first applying $\distB(j)$ and then $\kernel'(j)(i)$. Both lead to the same result: $\dist(i) \cdot \kernel(i)(j) = \distB(j) \cdot \kernel'(j)(i)$. This is Bayes' law.

With this, the proof of \autoref{rule:pC-swap} uses \autoref{rule:pC-fuse} to merge both pC-modalities, then rewrites the distribution index using \autoref{rule:pC-reindex}, then again uses \autoref{rule:pC-fuse} in the reverse direction.
We can derive \autoref{rule:pC-swap} entirely in \genlogic, generalizing \Bluebell's derivation to all pRAs:
\begin{equation*}
\label{eq:bayes-derivation}
\begin{aligned}
  \ccomb{\dist}{i}{\ccomb{\kernel(i)}{j}{\Phi(i,j)}}
  &\provesIff\ccomb{\dist\fuse\kernel}{(i,j)}{\Phi(i,j)}
    &&\text{(\autoref{rule:pC-fuse})}\\
  &\quad\provesIff\ccomb{\pushforward{\mathsf{swap}}{(\dist\fuse\kernel)}}{(j,i)}{\Phi(i,j)}
    &&\text{(\autoref{rule:pC-reindex})}\\
  &\quad\provesIff\ccomb{\distB\fuse\kernel'}{(j,i)}{\Phi(i,j)}
    &&(\pushforward{\mathsf{swap}}{(\dist\fuse\kernel)} = \distB\fuse\kernel'~ \text{ by Bayes' law)}\\
  &\quad\provesIff\ccomb{\distB}{j}{\ccomb{\kernel'(j)}{i}{\Phi(i,j)}}
    &&\text{(\autoref{rule:pC-fuse}).}
\end{aligned}
\end{equation*}
With this, \autoref{rule:pC-swap} automatically also becomes a rule of \pcOL's outcome conjunction, of \Amaryllis's conditioning modality, and of any other discrete pRA.

 \section{Preliminaries}

\textbf{Ordered resource algebras.} An \emph{ordered resource algebra} (ORA) consists of a \textit{resource carrier} $\monoid$,
a composition $\mop:\monoid\times\monoid\to\monoid$, a unit
$\munit\in\monoid$, a validity predicate $\mval$, a preorder $\oraorder$
on $\monoid$, and a \emph{persistent core}
$\mcore{-}:\monoid\to\monoid$ that denotes the duplicable part of the resource. These satisfy
\[
\begin{gathered}
  (a\mop b)\mop c\raeq a\mop(b\mop c)\quad
  a\mop b\raeq b\mop a\quad
  \munit\mop a\raeq a\quad
  a\oraorder b\implies a\mop c\oraorder b\mop c\quad
  \mval(\munit)\quad
  \mval(a\mop b)\implies\mval(a)\\
  \mcore{a}\mop a\raeq a\quad
  a\oraorder b\land\mval(b)\implies\mval(a)\quad
  \mcore{\munit}\raeq\munit\quad
  \mcore{\mcore{a}}\raeq\mcore{a}\quad
  a\oraorder b\implies\mcore{a}\oraorder\mcore{b}\quad
  \mcore{a}\oraorder\mcore{a\mop b}.
\end{gathered}
\]

\textbf{Discrete distributions.} A discrete probability distribution
$\dist\in\Dist(A)$ assigns a probability $\dist(a)\in[0,1]$ to each $a\in A$,
with $\sum_{a\in A}\dist(a)=1$. Its \emph{support}
$\supp(\dist)\is\{a\in A\mid\dist(a)>0\}$ must be countable;
a distribution is \emph{finite} if its support is finite.
For $E\subseteq A$, we write
$\dist(E)\is\sum_{a\in E}\dist(a)$.
The Dirac distribution $\dirac{a}$ assigns mass $1$ to $a$ and $0$ elsewhere. 

The remaining preliminaries are only relevant for the continuous version of the framework.

\textbf{Probability spaces.} A \emph{$\sigma$-algebra} $\salg$ on $A$
is a collection of subsets of $A$ containing $A$ and closed under complements
and countable unions. Its members are the \emph{measurable events}.
A probability space on $A$ is a pair $\psp=(\salg,\dist)$, where
$\dist:\salg\to[0,1]$ is a \emph{probability measure}:
$\dist(\emptyset)=0$, $\dist(A)=1$, and
$\dist(\bigcup_{n\in\mathbb{N}}E_n)=\sum_{n\in\mathbb{N}}\dist(E_n)$
for every sequence of pairwise disjoint measurable events $E_n$.

\textbf{Almost everywhere.} A property $\Phi$ holds
\emph{$\dist$-almost everywhere}, written $\aeall{\dist}{a}\Phi(a)$,
if there is a measurable event $N\in\salg$ with $\dist(N)=0$ such that
$\Phi(a)$ holds for every $a\in A\setminus N$.
Almost-sure equality of two functions means that they are equal
$\dist$-almost everywhere. A probability measure with measurable singletons is \emph{discrete} if
for some countable $S\subseteq A$, $\dist(A\setminus S)=0$. 

\textbf{Measurable maps.} A map $f:(A,\salg)\to(B,\salgalt)$ is
\emph{measurable} if $f^{-1}(E)\in\salg$ for every $E\in\salgalt$.
It is \emph{bimeasurable} if it is measurable and also
$f(E)\in\salgalt$ for every $E\in\salg$.

For a probability space $\psp=(\salg,\dist)$ on $A$
and a measurable map $f:(A,\salg)\to(B,\salgalt)$, its \textit{pushforward} is defined as
  $\pushforward{f}{\psp}\is(\salgalt,\pushforward{f}{\dist})$ where
  $(\pushforward{f}{\dist})(E)\is\dist(f^{-1}(E))$ for
  $(E\in\salgalt)$.

\textbf{Dirac measures.} On a measurable space $(A,\salg)$, the Dirac
measure $\indexdirac{a}{\salg}$ assigns probability $1$ to each measurable
event containing $a$ and $0$ to every other measurable event.
The resulting probability space is $(\salg,\indexdirac{a}{\salg})$;
we omit the superscript when the $\sigma$-algebra is clear from the context.
 \section{General Probabilistic Resource Algebras}
\label{sec:full-framework}

In this section, we give the full definition of probabilistic resource algebras and \genlogic. 
\\
\textbf{Generalizing the class of distributions used.} In \autoref{sec:overview}, we presented the framework specifically for \textit{discrete} distributions: we presented the weighted sum $\wsum{\dist}{\kernel}$ and \ccmodality\ $\ccomb{\dist}{v}{P(v)}$ for discrete $\dist$. However, different probabilistic logics focus on different classes of distributions---\Amaryllis\ is restricted to finite distributions, while \Lilac\ considers a well-behaved subclass of continuous probability spaces.

To support these different classes, we generalize the indices of weighted sums from discrete distributions to probability spaces, and allow each instance to choose a suitable subclass $\distrclass: \mathsf{Type} \to \mathsf{PSp}$ for the weighted sum index.
More specifically, each \textit{admissible index class} $\distrclass$ must have $\sigma$-algebras that contain all singletons, must contain all Dirac probability spaces (for \autoref{rule:pC-Dirac}), and be closed under index renaming (for \autoref{rule:pC-reindex}) and fusion (for \autoref{rule:pC-fuse}). Examples of valid $\distrclass$ include the class of discrete distributions, the class of finite distributions, and the class used by \Lilac\ (countably generated probability spaces with all singletons). For discrete and finite classes, we omit the $\sigma$-algebra component $\salg$, since it is always $2^\Outcomes$ and the probabilities are fully defined by $\dist(a) \eqdef \dist(\{a\})$ for $a \in A$---this justifies the previously used notation for the weighted sum index.

Next, we will give a formal definition for admissible index classes. For that, we first need to give the general definition of the fusion operator (used in \autoref{rule:pC-fuse}, \autoref{sec:eris-mini}) on probability spaces.

\begin{definition}[General Fusion]
\label{def:fusion}
Let $\dist$ be a discrete distribution on $A$
and, for each $a\in A$, let $\psp_a$ be a probability space on $B_a$.
Their \emph{fusion} is defined by
$
  \dist\fuse\psp\is
    \DSum(\dist,(\fun a .\pushforward{{\iota_a}}{{\psp_a}}))$ where 
  $\qquad \iota_a(b)\is(a,b)
$.
Here, $\DSum$ is the direct sum from \autoref{sec:wsum}. The definition first computes $\pushforward{{\iota_a}}{\psp_a}$ to rename all the outcomes $b$ in $\psp_a$ to $(a,b)$, and then applies the direct sum to combine the resulting probability spaces using the weights of $\dist$.
In the discrete case, this definition reduces to what we have seen in \autoref{sec:eris-mini}: $(\dist \fuse \kernel) (a, b) = \dist(a) \kernel(a)(b)$.
\end{definition}

\begin{definition}[Admissible Index Class]
\label{def:admissible-distribution-class}
A class of probability spaces $\distrclass$ with measurable singletons
is an \emph{admissible index class} if
\begin{enumerate}[nosep]
  \item \textbf{Dirac.} For every $A$ and $a\in A$, there is a $\sigma$-algebra
    $\salg$ with $(\salg,\indexdirac{a}{\salg})\in\distrclass(A)$.
  \item \textbf{Index renaming.} If $\psp\in\distrclass(A)$,
    $\psp'\in\distrclass(B)$, and $f:A\to B$ is injective and
    bimeasurable with respect to their $\sigma$-algebras, then
    $\pushforward{f}{\psp}\in\distrclass(B)$.
  \item \textbf{Fusion.} If $\dist\in\distrclass(A)$ is discrete
    and $\psp(a)\in\distrclass(B(a))$ for every $a\in A$, then
    $
      \dist\fuse\psp
        \in\distrclass\bigl(\{(a,b)\mid a\in\supp(\dist),\ b\in B(a)\}\bigr).
    $
\end{enumerate}
\end{definition}
\vspace{0.2cm}
\textbf{Generalizing pC-frame.} In \autoref{sec:overview}, we have seen the rule \autoref{rule:pC-frame} for framing assertions into the \ccmodality. This rule holds unconditionally for most of our pRA instances.

However, \Amaryllis\ has shown that \autoref{rule:pC-frame} is fundamentally incompatible with a key resource algebra construction: Iris's widely used \textit{authoritative resource algebra}. Generalized to \genlogic, the high-level issue is that this construction contains two parts that depend on each other: if one part is decomposed using the \ccmodality, the other part needs to be decomposed in the same way and \emph{cannot} just be framed into the \ccmodality. For more details, see the \Amaryllis\ paper~\cite{amaryllis}.

In order to still support framing, \Amaryllis\ proposes a \textit{frameable modality} $\mfble{P}$ to identify assertions that can soundly be moved into its conditioning modality, which is their \ccmodality. Expressed as a \genlogic\ law:
\[
  \inferruleleft{pC-frame-general}{}
    {\rulelabel{pC-frame-general}\mfble{P}\sepand\bigl(\ccomb{\dist}{i}{\Phi(i)}\bigr)
      \proves\ccomb{\dist}{i}{\bigl(\mfble{P}\sepand\Phi(i)\bigr)}.}
\]
Since we would like to support resource algebras like Iris's authoritative RA, we adopt \Amaryllis's frameable modality and generalize it to pRAs. Concretely, every pRA instance $M$ can specify a \textit{frameable core} $\fble{\cdot} : M \to M$ that denotes, for each resource, which part of it can be framed into the weighted sum. For example, in the \Amaryllis\ instance, the frameable core is what can be established without the authoritative element; in \pcOL\ and \Eris, it is everything.

Now, $\mfble{P}$ holds on a resource $a$ if $P$ holds on the frameable core of $a$: $\mfble{P}(a) \eqdef P(\fble{a})$. For all instances with frameable core defined as the identity, we have that $\mfble{P} \provesIff P$ and thus $\autoref{rule:pC-frame}$ follows from $\autoref{rule:pC-frame-general}$.
\\ 
\textbf{Defining probabilistic resource algebras.} We now provide the algebraic axioms that each pRA instance needs to satisfy.
\begin{definition}[Probabilistic Resource Algebra]
\begin{samepage}
\label{def:general-pra}
A \textit{probabilistic resource algebra} over an admissible index class $\distrclass$ is an ORA $M$ equipped with a weighted sum
$\wsumfn:\forall A.\ \distrclass(A)\to(A\to\monoid)\to\monoid$
and a \emph{frameable core} $\fble{-}:\monoid\to\monoid$
that satisfy the axioms in \autoref{fig:general-pra-axioms}.
\end{samepage}
For the discrete case, the \emph{almost-everywhere} quantification $\aeall{\dist}{v}{\Phi(v)}$ is quantification over the support: $\forall v \in \supp{\dist}.~\Phi(v)$.
\end{definition}

\begin{figure}[t] \small
\[
\begin{aligned}
  &\axiomlabel{wsum-proper}{wsum-proper}\rulename{wsum-proper}&&
    (\aeall{\dist}{v}\kernel(v)\raeq\kernel'(v))
    \implies\wsum{\dist}{\kernel}\raeq\wsum{\dist}{\kernel'}\\
  &\axiomlabel{wsum-valid}{wsum-valid}\rulename{wsum-valid}&&
    \mval(\wsum{\dist}{\kernel})
    \implies\aeall{\dist}{v}\mval(\kernel(v))\\
  &\axiomlabel{wsum-mono}{wsum-mono}\rulename{wsum-mono}&&
    \begin{aligned}[t]
    &\mval(\wsum{\dist}{\kernel})\land
      (\aeall{\dist}{v}\kernel(v)\oraorder\kernel'(v))
    \implies\wsum{\dist}{\kernel}\oraorder\wsum{\dist}{\kernel'}
    \end{aligned}\\
  &\axiomlabel{wsum-dirac}{wsum-Dirac}\rulename{wsum-Dirac}&&
    \wsum{\dirac{v}}{\kernel}\raeq\kernel(v)\\
  &\axiomlabel{wsum-fuse}{wsum-fuse}\rulename{wsum-fuse}&&
    \begin{aligned}[t]
    &{\color{gray}\dist \text{ discrete} \implies} 
    \wsum{\dist}{\lambda v.\ \wsum{\distB(v)}{\lambda w.\ \kernel(v,w)}}
      \raeq\wsum{\dist\fuse\distB}{\kernel}
    \end{aligned}\\
  &\axiomlabel{wsum-extend}{wsum-extend}\rulename{wsum-extend}&&
    \begin{aligned}[t]
    &\wsum{\dist}{\kernel}\oraorder a
    \implies\exists\kernel'.\
      \wsum{\dist}{\kernel'}\raeq a
      \land(\aeall{\dist}{v}\kernel(v)\oraorder\kernel'(v))
    \end{aligned}\\
  &\axiomlabel{wsum-reindex}{wsum-reindex}\rulename{wsum-reindex}&&
    \begin{aligned}[t]
    &f \text{ injective {\color{gray}and bimeasurable }}\implies
    \wsum{\pushforward{f}{\dist}}{\kernel}
      \raeq\wsum{\dist}{\kernel\circ f}
    \end{aligned}\\
  &\axiomlabel{wsum-frame}{wsum-frame}\rulename{wsum-frame}&&
    \begin{aligned}[t]
    &\mval(\wsum{\dist}{\kernel})\implies
    \wsum{\dist}{\kernel}\mop\fble{a}
      \raeq\wsum{\dist}{\lambda v.\ \kernel(v)\mop\fble{a}}
    \end{aligned}\\
  &\axiomlabel{wsum-fcore}{wsum-fcore}\rulename{wsum-fcore}&&
    \begin{aligned}[t]
    &\mval(\wsum{\dist}{\kernel})\implies
    \fble{\wsum{\dist}{\kernel}}
      \raeq\wsum{\dist}{\lambda v.\ \fble{\kernel(v)}}.
    \end{aligned}
\end{aligned}
\]
\vspace{0.0cm}
\[
\begin{gathered}
  \fble{\fble{a}}\raeq\fble{a}\qquad
  \fble{a}\oraorder a\qquad
  \fble{\munit}\raeq\munit \qquad
  a\oraorder b\implies\fble{a}\oraorder\fble{b}\qquad
  \mval(a\mop b)\implies
    \fble{a\mop b}\raeq\fble{a}\mop\fble{b}
\end{gathered}
\]
\caption{Probabilistic Resource Algebra Axioms. In {\color{gray} grey:} side conditions that are always satisfied for discrete $\distrclass$}
\label{fig:general-pra-axioms}
\end{figure}

\autoref{ax:wsum-proper} states that the weighted sum must be proper with respect to almost-sure equality: If the branches are the same except for some event of probability 0, their weighted sum should also be the same. \autoref{ax:wsum-valid} states that a valid weighted sum must have valid branches. 
\autoref{ax:wsum-dirac} justifies \autoref{rule:pC-Dirac}, and \autoref{ax:wsum-frame} justifies \autoref{rule:pC-frame-general}. \autoref{ax:wsum-reindex} justifies the general version of \autoref{rule:pC-reindex}, which, compared to the discrete version, requires the additional side condition that $f$ must be bimeasurable.

The pRA framework supports fusion only if the outer weighted sum is over a discrete distribution: this is an additional side condition for the general \autoref{rule:pC-fuse}. The reason for that is that the inner decompositions may each exclude a different event of probability 0. The fused decomposition must cover all these branchwise exceptions by one measurable event of probability 0. For a discrete outer distribution, this is possible because there are only countably many inner branches. For a continuous outer distribution, such a measurable null cover need not exist.

The general \autoref{rule:pC-fuse} with discrete outer index is justified by \autoref{ax:wsum-fuse} and \autoref{ax:wsum-extend}. \autoref{ax:wsum-extend} is needed because each branch may discard some information before further decomposing the remaining resource: \autoref{ax:wsum-extend} ensures that it is equivalent to directly decomposing the larger resource and then discarding information in each sub-branch. In other words, discarding resources does not enable new ways to decompose.

\autoref{ax:wsum-fcore} and the remaining axioms for the frameable core ensure the frameable core indeed denotes a subresource, and that frameability can be established compositionally. They justify the following rules for the frameable modality, inherited from \Amaryllis :
\[
\begin{gathered}
    \inferrule{}{P\proves Q \implies \mfble{P}\proves\mfble{Q}}
    \qquad \mfble{P}\proves P
    \qquad \mfble{(\mfble{P})}\provesIff\mfble{P}
    \qquad \mfble{\purefact{\phi}}\provesIff\purefact{\phi}
    \\[2pt]
  \mfble{(P\land Q)}\provesIff\mfble{P}\land\mfble{Q}
    \qquad \mfble{(P\lor Q)}\provesIff\mfble{P}\lor\mfble{Q}
    \qquad \mfble{(\exists x.\ \Phi(x))}\provesIff\exists x.\ \mfble{\Phi(x)} \\[2pt]
  \mfble{(\forall x.\ \Phi(x))}\provesIff\forall x.\ \mfble{\Phi(x)}
    \qquad \mfble{P}\sepand\mfble{Q}\proves\mfble{(P\sepand Q)}
    \qquad \ccomb{\dist}{i}{\mfble{\Phi(i)}}\proves\mfble{\bigl(\ccomb{\dist}{i}{\Phi(i)}\bigr)}
\end{gathered}
\]

\textbf{Defining \genlogic.}
We can now put everything together and formally define \genlogic\ over a general pRA $M$. Even though our resources are not step-indexed, the logic is step-indexed in the usual way. The \genlogic\ assertions $\pPred(M)$ are upwards-closed predicates on resources and downward-closed on step indexes. The connectives $\forall, \exists, \land, \lor, *, \wand, \later$ and the entailment $\entails$ are all defined in the standard way; the \ccmodality\ and the frameable modality were discussed before.
Compared to the discrete \ccmodality~(\autoref{def:cc}), we use almost-everywhere quantification for the general case.
\[
\begin{gathered}
  \pPred(M)\eqdef\{P:\Nat\times M\to\mProp\mid
    \forall n.\ \forall m\le n,a,b.\ P(n,a)\land a\oraorder b\implies P(m,b)\}
  \\[2pt]
\begin{aligned}[t]
  P\proves Q&\eqdef\forall n,a.\ \mval(a)\land P(n,a)\implies Q(n,a)\\[1pt]
  (P\sepand Q)(n,a)&\eqdef\exists b,c.\ b\mop c\oraorder a\land P(n,b)\land Q(n,c)\\[1pt]
  (P\wand Q)(n,a)&\eqdef\forall m\le n,b.\ \mval(a\mop b)\land P(m,b)\implies Q(m,a\mop b)\\[1pt]
  \bigl(\ccomb{\dist}{v}{\Phi(v)}\bigr)(n,a)&\eqdef\exists\kernel.\
    \wsum{\dist}{\kernel}\oraorder a\land\aeall{\dist}{v}\Phi(v)(n,\kernel(v))
\end{aligned}
\quad
\begin{aligned}[t]
  \ownM{b}(n,a)&\eqdef b\oraorder a\\[1pt]
  \purefact{\phi}(n,a)&\eqdef\phi\\[1pt]
  (\mfble{P})(n,a)&\eqdef P(n,\fble{a})\\[1pt]
  (\later P)(0,a)&\eqdef\top\\[1pt]
  (\later P)(n+1,a)&\eqdef P(n,a).
\end{aligned}
\end{gathered}
\]

The primitive \genlogic\ rules were already discussed throughout the previous sections, except for \autoref{rule:pC-later}, which was not needed yet:

\begin{mathpar}
  \inferruleleft{pC-later}{}
    {\rulelabel{pC-later}\ccomb{\dist}{i}{\later\Phi(i)}\proves
      \later\bigl(\ccomb{\dist}{i}{\Phi(i)}\bigr)}
\end{mathpar}

For the general versions of the other rules, all quantification over the support is replaced with almost-everywhere quantification. \appendixref{app:modality-rules} contains an overview with all primitive rules for the \ccmodality\ and the frameable modality in one place.
 \section{Instance Case Studies}
\subsection{Shared Infrastructure for Error Credits, Expected Time Credits, and Couplings}
\label{sec:lifting-template}

In \autoref{sec:eris-mini}, we saw how to use the \ccmodality\ to derive a simple program logic with error credits. The mechanism at work there is in fact more general: the concept of `decomposing the resource after every sample' is not specific to \Eris: It is a key pattern in \textit{lifting-based probabilistic logics (LPLs)}.

LPLs like \Eris, \Tachis, \pRHL, \Clutch\ or \Approxis\ embed probabilistic reasoning mechanisms such as error credits into non-probabilistic logics. Their adequacy theorems \textit{lift} these to probabilistic guarantees about program execution. In contrast, \textit{distributional probabilistic logics}, such as \pcOL, directly provide assertions over distributions of program state. Since LPLs are based on non-probabilistic logics, they need to, after each sample, continue verification separately for each possible outcome. This is exactly why LPLs that rely on probabilistic resources often decompose them across the possible continuations.

As demonstrated in \autoref{sec:eris-mini} for error credits, decomposing after every sample can be encoded by applying the \ccmodality\ after every program step. In this section, we provide evidence for the generality of this construction across LPLs: in the following, we will define a weakest precondition and adequacy helper that are shared across our \Eris-style, \Tachis-style, and relational coupling instances. Compared to the construction in \autoref{sec:eris-mini}, this weakest precondition also supports other resources, nondeterminism, and state. However, since we do not cover step-indexed resources, this construction does not recover full \Eris/\Tachis, which also support Iris invariants and higher-order ghost state. The coupling instance will be discussed in the next section.

We have seen that error credits form a pRA. In fact, \textit{expected time credits} from \Tachis\ \cite{tachis} form the exact same pRA: just like error credits, they can be decomposed in an expectation-preserving way. Thus, we will now refer to that pRA as the \textit{credit pRA} and use $\expc{x}$ for both error and expected time credits. The only difference is whether the credits are used to pay for errors or for costly program steps (\eg one credit per program step when measuring expected time).

We start with a pRA construction that will allow us to add resources like points-tos. For that, we define a \textit{flat} pRA that equips any ORA with a $\wsumfn$ that requires all branches to be equal. A flat resource can then not be decomposed by the \ccmodality, but it can be framed into all~branches. 
\begin{definition}[Flat pRA]
\label{def:flat-pra}
For an ORA $M$, its \emph{flat pRA} 
$\flatpra{M}\eqdef M\uplus\{\mundef\}$ inherits resource equivalence, order, composition, validity, unit, and
persistent core from $M$. The invalid element $\mundef$ is added on top of the resource order and $x \mop \mundef \eqdef \mundef$ for all $x$. For the weighted sum, $\wsum{\dist}{\kernel} = a$ if $\kernel(i) = a$ for $\dist$-almost every $i$, else $\mundef$. All elements are frameable: $\forall a.~ \fble{a} = a$.
\end{definition}
For example, to obtain both error credits and points-tos, we can take the product of the error credit pRA and the flat pRA over Iris's points-to RA. Here, the \textit{product pRA} lifts all pRA operations, including the weighted sum, componentwise.

Our lifting-based weakest precondition definition is built generically for pRAs that are the product of a flat pRA and another pRA. The flat component is meant to model standard resources, while the second component captures the probabilistic resources. We also restrict attention to \textit{affine} pRAs with identity frameable core where affineness means they satisfy $a\oraorder a\mop b$ for all $a, b$. If \genlogic\ is instantiated with an affine pRA, the weakening rule holds: $P * Q \entails P$.

To keep the standard resources like points-tos up to date with the current program state, we use Iris's \textit{frame-preserving update modality} $\pvs{}{P}$.\footnote{Unlike Iris's uPred, \genlogic\ does not, by default, include an update modality. The reason for this is that different probabilistic separation logics require different updates: \Amaryllis's probabilistic frame-preserving update also requires preservation of the \ccmodality; non-affine logics like \BaSL\ would also need additional update restrictions that ensure that non-discardable resources cannot be updated away. Nevertheless, existing update notions like Iris's frame-preserving update and \Amaryllis's probabilistic frame-preserving update are implemented as generic optional \genlogic\ extensions and can be imported by any logic that wishes to use them.} Intuitively, $\pvs{}{P}$ states that $P$ holds after changing the resource to some arbitrary other resource that is also compatible with every valid frame. Here, we apply the update only to the flat part of the pRA, leaving the other part unchanged.
\[
\begin{aligned}
  (\pvs P)(n,a)\eqdef{}&\forall f\in M.\ \mval(a\mop f)\implies{}
  \exists b\in M.\ \pi_2(b)=\pi_2(a)\land\mval(b\mop f)\land P(n,b).
\end{aligned}
\]
With this, we can define the lifting-based weakest precondition.
\begin{definition}[Lifting-Based Weakest Precondition]
\label{def:lifting-wp}
Let $\configStep{e}{\sigma}{\dist}$ be a small-step relation with
$\dist\in\Dist(\Expr\times\State)$. A pair $\expr, \pstate$ is \textit{reducible} if
$\exists\dist.\ \configStep{e}{\sigma}{\dist}$.
Fix a \textit{state interpretation} $\stateinterp:\State\to\assertions{M}$
and a \emph{cut assertion} $\cutassert\in\assertions{M}$ that satisfies
$
  (\cutassert\proves\ccomb{\dist}{x}{\cutassert})
$.
For $\Phi:\Val\to\assertions{M}$, the weakest precondition is the
guarded fixpoint of the following:
\[
\begin{aligned}
  \wpre{v}{\Phi}&\eqdef\cutassert\lor\Phi(v)\\
  \wpre{e}{\Phi}&\eqdef\cutassert\lor
    \forall\sigma.\ \stateinterp(\sigma)\wand
    \Bigl(\purefact{\reducible{e}{\sigma}}\land{}\\
  &\qquad\forall\dist.\ \purefact{\configStep{e}{\sigma}{\dist}}\wand
    \ccomb{\dist}{(e',\sigma')}{
      \bigl(\cutassert\lor\later\pvs
        (\stateinterp(\sigma')\sepand\wpre{e'}{\Phi})\bigr)}\Bigr).
\end{aligned}
\]
\end{definition}
The wp follows the structure of a standard Iris weakest precondition, except for the \ccmodality\ and the cut assertion $\cutassert$. The purpose of the cut assertion is to model the error credit shortcut: it is instantiated with $\errc{1}$ in logics with error credits and with $\False$ otherwise, such that the verification can stop once a full error credit is reached. The \ccmodality\ is used as in \autoref{sec:eris-mini}: after every step, the probabilistic resource is decomposed along the possible outcomes of the step.

The state interpretation $S$ is used to connect the physical state to the logical state. In particular, it can be used (in combination with the update modality) to ensure that the points-to assertions stay in sync with the heap. This works in the same way as in other Iris-based developments: we omit the details here and refer the interested reader to the Iris paper \cite{iris}. In the \Tachis\ instance, the state interpretation also ensures that credits are paid for every costly operation: the state interpretation contains an assertion that captures one credit for one unit of physical cost: $\errc{\pi_{\mathsf{cost}}(\pstate)}$.

Compared to the wp presented in \autoref{sec:eris-mini}, this one also allows for non-deterministic steps: one pair of expression and state may have multiple possible successor distributions. The verification result needs to hold for every possible non-deterministic choice. \\

\textbf{Generic adequacy helper.} Just like the wp, the adequacy helper lemma in \autoref{sec:eris-mini} can be generalized and reused for different logics. Compared to the simple wp there, this time, we also have to handle the update modality. Fortunately, the probabilistic part of the resource is not affected by updates. Thus, we can strip updates from any assertion that depends only on the probabilistic part. We formalize this definition with the following predicate.

We call a proposition $P$ over $\flatpra{M_1} \times M_2$ \textit{update irrelevant} if it only relies on resources in $M_2$:
$$\updirrel{P}\eqdef{}\forall n\in\Nat,\ a,b\in M.~
  \mval(a)\land\mval(b)\land\pi_2(a)=\pi_2(b)\land P(n,a)\implies P(n,b).$$
Update irrelevance can be established compositionally, and indeed allows us to remove updates:
\[
\begin{gathered}
   \qquad \updirrel{P}\implies(\pvs P\proves P)
  \qquad \updirrel{\purefact{\phi}} \qquad \updirrel{\ownM{(\varepsilon, b)}}\qquad
  \updirrel{P}\land\updirrel{Q}\implies\updirrel{P\lor Q}
  \\ \updirrel{P}\land\updirrel{Q}\implies\updirrel{P\sepand Q}\qquad
  \updirrel{P}\implies\updirrel{\later P}
  \qquad  (\forall i.\ \updirrel{\Psi(i)})\implies
    \updirrel{\ccomb{\dist}{i}{\Psi(i)}}
\end{gathered}
\]

With this, we can establish a generic adequacy helper that will be used for the adequacy proofs of the \Eris, \Tachis, and coupling instances. Like in \autoref{sec:eris-mini}, the adequacy helper lets us extract information about the distribution of possible execution paths from the wp.

The step predicate $\pathStep{(e,\sigma)}{n}{\rho}$ states that $\rho$ is the distribution of the possible execution paths that start in $(e, \sigma)$ and take at most $n$ steps. It is defined by
\[
\begin{gathered}
  \inferrule{}{\pathStep{(e,\sigma)}{0}{\dirac{\singletonpath{(e,\sigma)}}}}
  \quad
  \inferrule{\neg(\reducible{e}{\sigma})}
    {\pathStep{(e,\sigma)}{n}{\dirac{\singletonpath{(e,\sigma)}}}}
  \qquad
  \inferrule{\configStep{e}{\sigma}{\dist} \qquad
    \forall(e',\sigma')\in\supp(\dist).\
      \pathStep{(e',\sigma')}{n}{\rho_{e',\sigma'}}}
    {\pathStep{(e,\sigma)}{n+1}{
      \displaystyle\sum_{(e',\sigma')\in\supp(\dist)}\dist(e',\sigma')\,
        \pushforward{(\lambda\pi.\,\pathcons{(e,\sigma)}{\pi})}{\rho_{e',\sigma'}}}}
\end{gathered} 
\]
Here $\singletonpath{(e,\sigma)}$ is the singleton path and
$\pathcons{(e,\sigma)}{\pi}$ appends $(e,\sigma)$ to the beginning of the path $\pi$.
For each path $\pi$, write $(e_\pi,\sigma_\pi)$ for its endpoint.
\begin{lemma}[Generic Adequacy Helper]
\label{lem:generic-adequacy}

Fix an update-irrelevant postcondition $\Phi:\Val\to\assertions{M}$, and an update-irrelevant \emph{state observation} $\Theta:\State\to\assertions{M}$ such that $\stateinterp(\sigma')\proves\Theta(\sigma')$.

For $\pathStep{(e,\sigma)}{n}{\rho}$ and $\updirrel{\cutassert}$ we have
\[
  \stateinterp(\sigma)\sepand\wpre{e}{\Phi}
  \proves\later^{n}\ccomb{\rho}{\pi}{
    \left(\cutassert\lor\Theta(\sigma_\pi)\sepand
      \begin{cases}
        \Phi(e_\pi)&e_\pi\in\Val\\
        \purefact{\reducible{e_\pi}{\sigma_\pi}}&e_\pi\notin\Val.
      \end{cases}\right)}
\] 
\end{lemma}

The state observation $\Theta$ lets us extract information about the state from the wp. In the \Tachis\ instance, it is instantiated with $\Theta(\pstate) = \errc{\pi_{cost}(\pstate)}$ to extract the information that there was one credit paid for every unit of cost. In the \Eris\ instance, we do not need $\Theta$ and can set it to $\True$.

The adequacy helper is established fully in the logic consisting of \genlogic\ and the above laws about update irrelevance. The proof follows the same idea and uses the same \genlogic\ laws as the proof in \autoref{sec:eris-mini}, and additionally uses update irrelevance to strip the update modalities.

In the next section, we will see how to instantiate the lifting-based wp with a different kind of pRA, leading to a relational probabilistic logic.
 \subsection{An Instance for Relational Probabilistic Couplings}
\label{sec:relational}
The lifting-based wp is not specific to credits. Instantiating it with a pRA over program configurations yields a probabilistic relational logic: a left program is verified against a right specification program, establishing a relation (\textit{coupling}) between the outputs of both programs. 

This instance serves as a proof of concept, illustrating how the \genlogic\ infrastructure supports coupling proofs. We deliberately keep the instance simple; matching the expressiveness and proof support of state-of-the-art relational probabilistic logics such as (a non-step-indexed version of) \Clutch\ \cite{clutch} would require a substantially richer construction, which we leave to future work.

A \textit{coupling} of two distributions $\dist_1\in\Dist(A_1)$ and $\dist_2\in\Dist(A_2)$ is a joint distribution $\gamma\in\Dist(A_1\times A_2)$ which retains the probabilities of each $a_1 \in \dist_1$ and $a_2 \in \dist_2$ but may introduce dependencies between them. Coupling the output distributions of two programs establishes a relation between them: if the coupling assigns positive probability only to pairs in $\Theta$, then every set $X$ of outputs of the first program is at most as likely as the set $\Theta[X]$ of related outputs of the second. In particular, couplings can be used to reason about program equivalence: two distributions $\dist_1$ and $\dist_2$ are equal if there is a coupling $\gamma$ with $\supp{\gamma} \subseteq (=)$.

Following \Clutch, we verify the left program with a unary weakest precondition, while the specification program is owned as a ghost resource $\spec{\cdot}$ that the proof executes alongside it. In our instance, this resource is a \textit{probabilistic configuration}: a distribution over configurations $c \in \Expr \times \State$ of the specification program.

For the specification program, only the output distribution is relevant for the verification. Therefore, we define two probabilistic configurations to be equivalent if they result in the same output distribution, and quotient the pRA carrier over this equivalence. In particular, this means that if a configuration $\expr, \pstate$ terminates in an output distribution $\pconfig$, it holds that $\spec{\dirac{\expr, \pstate}} \provesIff \spec{\pconfig}$. This is in contrast to \Clutch, where executing the program requires an update.

We can then use the \ccmodality\ to couple the left program with the specification program. For that, recall that the lifting-based wp (\autoref{def:lifting-wp}) allows decomposing the probabilistic resource after every step. Suppose, for example, both programs flip a coin and we want to couple their results so that they agree. When the left coin returns \(b\), the proof should therefore receive a specification resource whose result is also \(b\). We obtain these resources by first replacing the specification with its output distribution and then decomposing it along the distribution of the left~sample:
\[
  \spec{\dirac{\flip}} \provesIff 
  \spec{\Ber{\onehalf}} \provesIff 
  \ccomb{\Ber{\onehalf}}{b}{\spec{\dirac{b}}}.
\]

Next, we formally define the pRA used for the specifications, which we call the \textit{program pRA}.

Assume a step function $\specstep:\Cfgs\pfn\Dist(\Cfgs)$ for the language. For simplicity, we do not consider nondeterminism: every configuration $c = (\expr, \pstate)$ has a unique \textit{output} distribution $\specout(c)\in\SubDist(\Vals)$, the least solution of
\[
  \specout(v,\sigma)=\dirac{v}\quad\
  \specout(c)=\textstyle\sum_{c'}\specstep(c)(c')\,\specout(c')\ \ (c\text{ reducible})\quad\
  \specout(c)=0\ \ (c\text{ stuck}),
\]
which we extend to $\pconfig\in\Dist(\Cfgs)$ by $\specout(\pconfig)\eqdef\sum_c\pconfig(c)\,\specout(c)$.
\begin{definition}[Program pRA]
\label{def:program-pra}
For \emph{probabilistic configurations} $\pconfig,\pconfig'\in\Dist(\Cfgs)$, let $\pconfig\pconfigequiv\pconfig' \eqdef \specout(\pconfig)=\specout(\pconfig')$. The \emph{program pRA} has carrier
$
  \progpra\eqdef\{\munit\}\uplus\bigl(\Dist(\Cfgs)/{\pconfigequiv}\bigr)\uplus\{\mundef\}.
$
Write $\pconfigclass{\pconfig}$ for the equivalence class of $\pconfig$. The unit is $\munit$, and $\mval(a)\iff a\ne\mundef$. Composition is given by $\munit\mop a=a\mop\munit=a$ and $a\mop b=\mundef$ when $a,b\ne\munit$. The order and cores are
$
  a\oraorder b \eqdef a=b\lor a=\munit\lor b=\mundef,
  \mcore{a}=\munit,
  \fble{a}=a.
$
For $\dist\in\Dist(I)$ and $\kernel:I\to\progpra$, the weighted sum is
\[
  \wsum{\dist}{\kernel}\eqdef
  \begin{cases}
    \munit & \text{if }\forall i\in\supp(\dist).\ \kernel(i)=\munit,\\
    \pconfigclass{\sum_{i\in\supp(\dist)}\dist(i)\,\pconfig_i}
      & \text{if }\forall i\in\supp(\dist).\ \kernel(i)=\pconfigclass{\pconfig_i},\\
    \mundef & \text{otherwise},
  \end{cases}
\]
where the second case uses any representatives $\pconfig_i\in\Dist(\Cfgs)$; it is independent of their choice. We omit the class brackets when using probabilistic configurations as resources.
\end{definition}
For the program logic, we take $M\eqdef\flatpra{A}\times\progpra$ for any affine ORA $A$, define specification ownership $\spec{\pconfig}\eqdef\ownM{(\munit,\pconfig)}$, and instantiate the lifting-based wp (\autoref{def:lifting-wp}) with $\cutassert\eqdef\False$. Unlike in \Clutch, $\spec{\pconfig}$ owns a distribution over whole specification configurations; there is no separate points-to assertion for the specification heap. Overcoming this limitation would require a more sophisticated pRA construction. 

\textbf{Relational Weakest Precondition.} For stating relational specifications, we use the lifting-based wp to \textit{derive} a relational weakest precondition $\rwpc{e}{c}{Q}$ that relates a left expression $e$ to a specification configuration $c$. The postcondition $Q$ relates the left return value to the final specification value and state. For example, the following rwp states that the results of two programs can be coupled to agree:
$
  \proves\rwpc{e_L}{(e_R,\sigma)}
    {v,(v',\sigma').\ \purefact{v=v'\land\sigma'=\sigma}}.
$

The key rules for reasoning with the relational wp are displayed in \ref{fig:rwp-rules}.
\begin{figure}[t] \small
\centering
\begin{mathpar}
  \inferrule*[lab=rwp-val]{}
    {\rulelabel{rwp-val}Q(v,(v',\sigma))\proves\rwpc{v}{(v',\sigma)}{Q}}
  \and
  \inferrule*[lab=rwp-left]{}
    {\rulelabel{rwp-left}\wpre{e}{v.\ \rwpc{v}{c}{Q}}\proves\rwpc{e}{c}{Q}}
  \and
\inferruleleft{rwp-right}{}
    {\specstep(c)=\dirac{c'} \Rightarrow \rulelabel{rwp-right}\rwpc{e}{c'}{Q}\proves\rwpc{e}{c}{Q}}
  \and
\inferruleleft{rwp-couple}{}
    {\rulelabel{rwp-couple}\bigl(\forall i\in\supp(\dist).\ \rwp{i}{\pconfig_i}{\Psi}\bigr)\proves
      \rwp{\Sample{\dist}}{\textstyle\sum_i\dist(i)\,\pconfig_i}{\Psi}} 
\end{mathpar}
\caption{Selected rules for the relational weakest precondition.}
\label{fig:rwp-rules}
\end{figure}
\autoref{rule:rwp-val} is for relating two values. \autoref{rule:rwp-left} allows executing the left program, \autoref{rule:rwp-right} allows executing deterministic steps on the specification program. \autoref{rule:rwp-couple} lets us couple each outcome of the left sample with a distribution of specification configurations.

For example, consider one fair coin on the left and two independent fair coins on the right:
$
  e_L\eqdef\flip,
  e_R\eqdef\Let x=\flip in \Let y=\flip in (x,y).
$
We couple the left result with the first component of the right result. Executing the specification exposes its uniform distribution over four pairs. We decompose this distribution as
$
  \pconfig=\tfrac12\pconfig_{\False}+\tfrac12\pconfig_{\True}$,
  $\pconfig_i\eqdef\tfrac12\dirac{((i,\False),\sigma)}
    +\tfrac12\dirac{((i,\True),\sigma)}$.
Applying \autoref{rule:rwp-couple} with $\dist=\Ber{\onehalf}$ leaves a branch relating each left result $i$ to $\pconfig_i$. Each branch follows from the value case of the relational wp: every pair in $\pconfig_i$ has first component $i$. The second specification coin remains random within each branch.

As a special case of \autoref{rule:rwp-couple}, we obtain the sampling rule of \pRHL :
\begin{mathpar}  \inferruleleft{rwp-couple-sync}
    {}
    {\rulelabel{rwp-couple-sync} \bigl(\forall i\in\supp(\dist).\ Q(i,(g(i),\sigma))\bigr)
      \proves\rwpc{\Sample{\dist}}{(\Sample{\pushforward{g}{\dist}},\sigma)}{Q}}
\end{mathpar}

The relational weakest precondition can be derived from the lifting-based wp as follows: For $\pconfig\in\Dist(\Cfgs)$ and $\Psi:\Val\to\Dist(\Vals\times\States)\to\pPred$,
\[
  \rwp{e}{\pconfig}{\Psi}\eqdef\forall K.\ \spec{\fillctx K[\pconfig]}\wand
  \wpre{e}{v.\ \exists\sres \in \Dist(\Val \times \State).\ \spec{\fillctx K[\sres]}\sepand\Psi(v,\sres)}.
\]
The postcondition relates the left value $v$ to the remaining distribution $\sres$ of specification values and states. We write
\(\rwpc{e}{c}{Q}\) as a shorthand for \(\rwp{e}{\dirac{c}}{v,\sres.\ \exists v',\sigma.\ \purefact{\sres=\dirac{(v',\sigma)}}\sepand Q(v,(v',\sigma))}
\).

Our adequacy theorem states that for each event $X$, the probability that the left program returns a value in $X$ is at most the probability of the spec returning a value related to some value in $X$.
\begin{theorem}[Relational Adequacy]
\label{thm:coupling-adequacy}
 If $\pathStep{(e,\sigma)}{n}{\rho}$ and $\proves\rwp{e}{\pconfig}{v,\sres.\ \purefact{\supp(\sres)\subseteq\Theta(v)\times\States}}$, then, for all $X \subseteq \Val$, the probability that $\rho$ ends with a value in $X$ is at most $\specout(\pconfig)(\bigcup_{v\in X}\Theta(v))$.
\end{theorem}
Our coupling instance is expressive enough to verify all examples provided in the original \pRHL\ paper. In contrast to \pRHL, we obtain left-partial couplings (like \Clutch) instead of exact couplings.

\textbf{Approximate Couplings.}  Thanks to the pRA framework, extending this construction to approximate couplings (in the style of \Approxis~\cite{approxis}) is straightforward: We use the product pRA to combine the program pRA and the credit pRA and instantiate $\cutassert\eqdef\errc{1}$. 

An overview of the rules for both the exact and approximate versions can be found in \appendixref{app:coupling-rules}.
 \subsection{Combining two pRA instances: \Amaryllis\ + Expected Time Credits}
\label{sec:amaryllis-tachis}

In this section, we use the pRA framework to combine the key reasoning mechanisms of \Amaryllis\ \cite{amaryllis} and \Tachis\ \cite{tachis}, constructing a logic that inherits \textit{both} \Amaryllis's abilities to reason about distributional assertions ($\distAs{X}{\dist}$) and (conditional) independence, and \textit{also} \Tachis's credit-based reasoning about expected cost.

The combined logic can express more than either logic alone. \Tachis\ supports expected cost analysis, but the user needs to decide the credit distribution directly when a sample happens. While this works well in many cases, it can be an issue if the sampling and the costly operations occur in separate parts of the program. For example, consider a sorting procedure $\shufflequicksort$ that first performs a random shuffle, and then executes \textit{deterministic} quicksort (which always uses the first element as a pivot) on the result. Ideally, we would like to verify the expected runtime of $\shufflequicksort$ modularly, using a general, reusable specification of the $\qsshuffle$ function. However, this is not possible in \Tachis: we cannot decide how to distribute the credits when shuffling without knowing how the shuffle result will be used.

On the other hand, distributional probabilistic logics (DPLs) like \pcOL\ and \Amaryllis\ instead allow specifying the \textit{distribution} of the program output. This is exactly what is needed to generally specify the output of $\qsshuffle$. However, they do not come with a notion of cost or runtime, and thus their only way to reason about cost would require adding ghost code that counts the cost explicitly.

Fortunately, the pRA framework provides us with a straightforward way to combine both approaches: We instantiate \genlogic\ with the product of the credit pRA and the pRA of a DPL of our choice. For this example, we choose \Amaryllis\ since it supports richer language features than other DPLs (in particular, function calls and dynamic allocation)\footnote{We slightly modify \Amaryllis's operational semantics: they only support binary sampling as a primitive and implement other finite sampling by repeated binary sampling. While this is not an issue in their setting, it is problematic when computing the expected time, since usually a sample is considered to have constant time. Thus, we add a primitive sampling operation for uniform sampling.}. \Amaryllis\ is, however, limited to finite distributions and terminating programs---the combined logic will inherit this limitation.

\Amaryllis\ is a pRA instance, and the induced \ccmodality\ is \Amaryllis's \textit{conditioning modality}, which behaves similarly to \pcOL's outcome conjunction. The weighted sum is \Amaryllis's weighted sum operation, which can be found in the original paper \cite{amaryllis}, but the details are not relevant here.

When combining \Amaryllis's pRA with the credit pRA, the induced \ccmodality\ still satisfies all of \Amaryllis's conditioning rules, and the modality gains a rule for distributing credits in an expectation-preserving way:
\begin{mathpar}
  \inferruleleft{credit-cond}
    {}
    {\rulelabel{credit-cond}
     \expc{\expec{\mu}{c}}\sepand
       \bigl(\ccomb{\mu}{i}{P(i)}\bigr)
     \proves\ccomb{\mu}{i}{\bigl(\expc{c(i)}\sepand P(i)\bigr)}}
\end{mathpar}
Most of \Amaryllis's conditioning rules can be derived in \genlogic, but some need a proof in the model. Which rules can and cannot be derived is the same as for the plain \Amaryllis\ instance (\autoref{tab:instance-rules}).

It remains to connect credits to the program cost. \Amaryllis's program logic is constructed using a derived weakest precondition, which, like the lifting-based wp, is also parametric in a \textit{state interpretation} that connects the physical and the logical state. Since \Amaryllis\ is distributional, the state in this case can be interpreted as a \textit{distribution} over physical states (\eg heaps) .
We extend the physical state to track the cost, such that, like in the \Tachis\ instance, we can use the state interpretation to make sure that costly operations consume credits: Given a state distribution $\dist$, we extend the state interpretation with $\expc{\expec{}{\pi_{cost}(\dist)}}$. In addition, like in the \Tachis\ instance, we also apply \Amaryllis's update modality only to \Amaryllis's part of the pRA and not to the credits.

With this, we recover \Amaryllis's program logic, with the difference that we now have to pay for every costly program step. In the new logic, we can now verify the expected runtime of the $\shufflequicksort$ procedure described above. For that, we choose a cost model that assigns a cost of 1 to every function application. In \Amaryllis's ML-like language with recursion but without loops, this is asymptotically the same as assigning a cost of 1 to every program step. For simplicity, we assume the list to be sorted has distinct entries.

In the new logic, we can verify $\shufflequicksort$ \textit{modularly} by first verifying a general specification for the Fisher-Yates random shuffle:
\begin{mathpar}
  \hoare
      {\qsarray{\ell}{\vec{x}}\sepand\expc{10|\vec{x}| + 4}}
      {\qsshuffle\,\ell\,|\vec{x}|}
      {\exists X.\;
        \distAs{X}{\Unif{\qsperms{\vec{x}}}}\sepand\qsarray{\ell}{X}}
\end{mathpar}
Here $\qsarray{\ell}{\vec{x}} \eqdef \Sep_{i=0}^{|\vec{x}|-1}(\ell\Ptradd i)\mapsto \vec{x}_i$ states that array $\vec{x}$ is stored in a consecutive part of the heap, beginning at location $\ell$. The postcondition states that after shuffling, the array content is uniformly distributed among all permutations of the original array $\vec{x}$. The proof follows the structure of \Amaryllis's random shuffle case study \cite{amaryllis}.

With this, we can now verify $\shufflequicksort$. We use $\mathcal{O}$-notation for simplicity - the mechanization relies on a concrete cost function.
\begin{mathpar}
  \hoare
    {\qsarray{\ell}{\vec{x}}\sepand\expc{\mathcal{O}(|\vec{x}|~ log~ |\vec{x}|)}}
    {\shufflequicksort\,\ell\,|\vec{x}|}
    {\qsarray{\ell}{\qssortlist{\vec{x}}}}
\end{mathpar}
The proof has a structure similar to that of \Tachis's randomized quicksort case study. Both the \Tachis\ proof and our proof decompose the credits in each recursive application of the algorithm, based on the rank of the current pivot. In \Tachis, the credits are decomposed at the sampling instruction that selects the pivot. In our program, quicksort deterministically uses the first element of the current subarray as the pivot. We use the distributional assertion from the shuffle specification to condition on this entry and decompose credits when the pivot is used.

 For $c:\vec{x}\to\Real_{\ge0}$ with $\expec{\Unif{\vec{x}}}{c}=b$, the key steps are the following:
\[
\begin{aligned}
  &\expc{b}\sepand\distAs{X}{\Unif{\qsperms{\vec{x}}}}\sepand\qsarray{\ell}{X}
  \\
  &\proves\expc{b}\sepand\Bigl(\ccomb{\Unif{\vec{x}}}{v}{\bigl(\ell\mapsto v\sepand
    \distAs{\mathsf{tail}(X)}{\Unif{\qsperms{\vec{x}\setminus\{v\}}}}\sepand\qsarray{\ell\Ptradd 1}{\mathsf{tail}(X)}\bigr)}\Bigr) &&\text{(cond. on pivot)}
  \\
  &\proves\ccomb{\Unif{\vec{x}}}{v}{\Bigl(\expc{c(v)}\sepand\ell\mapsto v\sepand
    \distAs{\mathsf{tail}(X)}{\Unif{\qsperms{\vec{x}\setminus\{v\}}}}\sepand\qsarray{\ell\Ptradd 1}{\mathsf{tail}(X)}\Bigr)} && \autoref{rule:credit-cond}
\end{aligned}
\]
The concrete derivation for the first step can be found in \appendixref{app:amaryllis-tachis}. The proof is almost entirely in \genlogic, but requires one additional \Amaryllis\ rule---stating that points-tos can be pulled out of the \ccmodality---which needs a separate proof in the model.

After conditioning on the pivot and distributing credits, the array is partitioned into larger and smaller elements. The two subarrays are disjoint, and their contents are independent. We can therefore apply the same reasoning to the recursive calls. 

The implementations of $\qsshuffle$ and $\shufflequicksort$ are standard and can be found in the Rocq development, together with the full proofs .
 \subsection{Distributional Probabilistic Logics as pRA Instances}
\label{sec:instance-overview}
Distributional Probabilistic Logics (DPLs) feature primitive assertions over distributions of program state. For reasoning about these assertions, modern DPLs support various modalities for probabilistic conditioning (\pcOL's outcome conjunction, \Lilac's, \Amaryllis's and \BaSL's conditioning modalities, \Bluebell's joint conditioning modality). The concrete modelling varies, but all of them can be derived from the \ccmodality .

In this section, we discuss how \BaSL, \Lilac\ and \Bluebell\ form pRA instances. \Amaryllis\ and \pcOL\ were discussed already (\autoref{sec:amaryllis-tachis}, \autoref{sec:wsum}). Afterwards, we compare the laws provided in the original papers with the generic laws of the \ccmodality.

\textbf{\Lilac.} \Lilac\ \cite{lilac} pioneered the idea of using a modality for probabilistic conditioning. It is also our first continuous instance: its weighted sum index is the class of all continuous probability spaces that are countably generated and contain all singletons, where \textit{countably generated} means all events can be constructed from a countable set using unions and complements.
\Lilac's resources are probability spaces over the fixed sample space $[0, 1]^{\mathbb{N}}$. $(\salg,\nu)$ share
a fixed sample space $\Omega$~\cite{lilac}.

\Lilac's conditioning modality $\lilaccond{x}{X}{P(x)}$ asserts that $P(x)$ holds conditional on almost every value $x$ of the random variable $X$. Unlike in \pcOL, the $\sigma$-algebras remain equal in all branches. 

For the weighted sum of the \Lilac\ instance, we again compute a weighted combination of probability spaces, but need to make sure that the sigma algebras are all equal and that a random variable $X$ exists. Formally, for a probability space $(\mathcal A,\dist)$ and a kernel $\kernel: x \mapsto (\salg, \nu_x) $, define
\[
  \wsum{(\mathcal A,\dist)}{\kernel}
  =\left(\salg,\;E\mapsto\mathop{\textstyle\int}\nolimits_A\nu_x(E)\,\dist(\mathrm{d}x)\right),
\]
if there is a random variable $X$, such that $\aeall{\dist}{x}{\nu_x(X^{-1}\{x\})=1}$. Else, the sum is $\mundef$.
We can then derive \Lilac's conditioning modality from the \ccmodality: \footnote{Technically, this is the $\lilacowncond{x}{X}{\Phi(x)} \eqdef \lilacown{X}\land\lilaccond{x}{X}{\Phi(x)}$ variant of their conditioning modality. The original modality does not imply ownership, but is usually used in conjunction with ownership in their case studies. We directly use the version that implies ownership--all rules of the original modality remain sound for the variant.}
\[
  \lilaccond{x}{X}{\Phi(x)}
  \provesIff
  \exists\dist.\ \ccomb{(\mathcal A,\dist)}{x}{
    \bigl(X\eqas x\sepand\Phi(x)\bigr)}.
\]
\textbf{\BaSL.} Bayesian Separation Logic (\BaSL) \cite{basl} is a logic for reasoning about Bayesian programs, which are probabilistic programs that feature an \textit{observe} primitive for restricting the possible outcomes of the samples after the fact. For example, a program could flip a coin and then observe that it came out true. \BaSL's model is mostly like \Lilac's, but with partial probability spaces (the probabilities do not have to sum up to 1). The weighted sum and conditioning modality are the same as in \Lilac.

\textbf{\Bluebell.} \Bluebell\ \cite{bluebell} is a logic that allows mixing unary and relational probabilistic reasoning principles. Its heart is a \textit{joint conditioning modality} that can be used, at the same time, for reasoning about probabilistic conditioning and about (asynchronous) relational couplings. \Bluebell\ inspired \genlogic : many of our general rules for the \ccmodality\ were first proposed as rules for \Bluebell's joint conditioning modality.

\Bluebell's resources are indexed families of probability
spaces (for example, a pair of probability spaces for a binary relational logic), paired with \textit{permission maps} that record fractional ownership of variables.
The weighted sum acts componentwise. If the $\sigma$-algebras do not agree, it is $\mundef$. Otherwise, writing a branch at component $i$ as $\kernel(x)_i=((\salg,\nu_{x,i}),p_{x,i})$, it is
\[
  \wsum{\dist}{\kernel}_i
  =\bigl(\bigl(\salg_i,
      \mathop{\textstyle\sum}\nolimits_{x\in\supp(\dist)}\dist(x)\nu_{x,i}\bigr),\,
      \sup\nolimits_{x\in\supp(\dist)}p_{x,i}\bigr),
\]

\textbf{Rule Comparison.} Most of the rules of the DPL instances we studied can be derived fully in \genlogic. This includes shared standard laws -- every logic has a rule for monotonicity of its modality -- but also more sophisticated rules like \Lilac's \rulename{c-total-expectation} or \BaSL's flagship rule \rulename{e-bayes}. Those two were proven directly in the model in the original papers, but are derived rules here. We also discover multiple new rules for \BaSL, \Lilac\ and \pcOL\ through the pRA framework. An overview can be found in \autoref{tab:instance-rules}.

\begin{figure}[tp]
\begin{minipage}{\textwidth}
\renewcommand{\thempfootnote}{\arabic{mpfootnote}} \small
\begin{tabular}{@{}>{\raggedright\arraybackslash}p{.03\textwidth}>{\raggedright\arraybackslash}p{.41\textwidth}>{\raggedright\arraybackslash}p{.245\textwidth}>{\raggedright\arraybackslash}p{\dimexpr.315\textwidth-6\tabcolsep\relax}@{}}
\toprule
 & Derived in \genlogic & Not derived in \genlogic
& New rules \\
\midrule

\verticalinstance{\Amaryllis{}}& \rulename{distr-subst}, \rulename{distr-dirac}, \rulename{own-subst},
  \rulename{sure-persistent}, \rulename{c-skolem}, \rulename{c-bind},
  \rulename{c-forall}, \rulename{c-fuse}, \rulename{c-intro},
  \rulename{c-dirac}, \rulename{c-mono}, \rulename{c-frame},
  all rules for $\mfble$;
& \rulename{c-upd-swap}, \rulename{c-rv}, \rulename{c-auth},
  \rulename{pointsto-str-convex}, \rulename{distr-str-convex}
& -
   \\
\addlinespace

\verticalinstance{\BaSL{}}& \rulename{e-$\ast$-weak1}, \rulename{e-$\ast$-weak2},
  \rulename{e-$\ast$-weak}, \rulename{e-bayes} (repaired)
&  -
& \rulename{pC-frame}, \rulename{pC-Dirac},
  \rulename{pC-reindex}, \rulename{pC-fuse}, \rulename{pC-pure},
  \rulename{pC-skolem} \\
\addlinespace

\verticalinstance{\Bluebell{}}& \rulename{c-cons}, \rulename{c-frame}, \rulename{c-unit-r},
  \rulename{c-skolem}, \rulename{c-fuse}, \rulename{c-true},
  \rulename{c-unit-l}, \rulename{c-transf}, \rulename{c-pure},
  \rulename{c-unassoc}, \rulename{prod-split}, \rulename{c-extract},
  \rulename{coupling}, \rulename{rl-convex}, \rulename{rl-merge};
& \rulename{c-and}, \rulename{and-to-star},
  \rulename{sure-str-convex} .
& - \\
\addlinespace

\verticalinstance{\Lilac{}}& \rulename{c-entail}, \rulename{c-indep}, \rulename{c-subst}, \rulename{indep-prod} (repaired), \rulename{ex-unif}, \rulename{c-total-expectation} (repaired).
&  -
& \rulename{pC-frame}, \rulename{pC-Dirac}, \rulename{pC-reindex},
  \rulename{pC-fuse}, \rulename{pC-pure}, \rulename{pC-skolem} \\
\addlinespace

\verticalinstance{\pcOL\footnotemark[1]}~& Fig.~4: \rulename{sure-mono} (1,1);
  \rulename{sure-sep} (1,4) (repaired);
  \rulename{$\pcoloutcome$-to-$\pcolnondet$} (2,1);
  \rulename{$\pcolnondet$-singleton} (2,2); \rulename{$\pcolnondet$-set-mono} (2,3);
  \rulename{$\pcoloutcome$-mono} (3,1); \rulename{$\pcoloutcome$-rename} (3,2);
  \rulename{$\pcoloutcome$-frame} (3,3).
  \S4.4: \rulename{$\pcolnondet$-mono},
  \rulename{$\pcolnondet$-rename}, \rulename{$\pcolnondet$-frame}.
& Fig.~4: weak separation rules;
  \rulename{$\pcoloutcome$-extract} (4,1) ;
  \rulename{$\pcoloutcome$-collapse} (4,3).
  \S4.4: \rulename{$\pcolnondet$-extract};
  \rulename{$\pcolnondet$-collapse},
  \rulename{$\pcolnondet$-convex}.
& \rulename{pC-Dirac}, \rulename{pC-reindex}, \rulename{pC-fuse},
  \rulename{pC-pure}, \rulename{pC-skolem}
   \\
\bottomrule
\end{tabular}
\footnotetext[1]{The names for \pcOL{} rules are introduced here; the paper does not provide names;
positions are (row, column).}
\end{minipage}
\caption{Overview for assertion logic rules stated in the original papers. Standard separation logic rules are omitted.
``Repaired'' rules were unsound as stated originally and are derived with additional side conditions. More details about the repairs can be found in
\protect\appendixref{app:rule-repairs}.}
\label{tab:instance-rules}
\end{figure}

\textbf{Rules not covered by \genlogic.} For the pRA instances, not all rules can be derived in \genlogic; some still need a proof in the model. When inspecting the non-derived rules in the table in \autoref{sec:instance-overview}, one can see that most of them are rules that allow getting information out of the \ccmodality: A crucial class of rules has the shape $\ccomb{\dist}{v}{Q * P(v)} \proves Q * \ccomb{\dist}{v}{P(v)}$ for certain classes of $P$ and $Q$ (\textit{strong convexity of Q}). In DPLs that support strong convexity laws, they are used extensively \cite{amaryllis,pcol, bluebell}.

However, in current instances, strong convexity requires carefully chosen, model-specific side conditions. The rules stated in pcOL and Bluebell are flawed for different reasons: our repairs require branch disjointness in pcOL and compatible permissions in Bluebell (see \appendixref{app:rule-repairs}). Amaryllis establishes strong convexity for points-to and distributional assertions, but only for finite distributions. It remains unclear which conditions support strong convexity in continuous logics.

We hope that future work will establish common principles for strong convexity in DPLs. These principles could then guide an extension of \genlogic\ with strong convexity laws.

 \section{Related and Future Work}
\label{sec:related-work}

\textit{Algebra over Giry Monad.} Our weighted sum is inspired by the category-theoretic notion of an \textit{Eilenberg-Moore algebra over the Giry monad} \cite{eilenbergmoorealgebra, girymonad}. Such an algebra consists of a carrier $M$ together with a measurable `averaging' map $\alpha: \mathsf{PSp}(M) \to M$ that satisfies $\alpha(\dirac{a}) = a$ and can be `flattened' $\alpha(\pushforward{\alpha}{f}) = \alpha(\fun B.\,\int \nu(B)\,f(d\nu))$ for $f\in\mathsf{PSp}(\mathsf{PSp}(M))$. $\alpha$ is closely related to the weighted sum: One can obtain a weighted sum that automatically satisfies \autoref{ax:wsum-proper}, \autoref{ax:wsum-dirac}, \autoref{ax:wsum-fuse} and \autoref{ax:wsum-reindex} by instantiating $\wsum{\dist}{\kernel} = \alpha(\pushforward{\kernel}{\dist})$. The key difference between instances of $\alpha$ and our weighted sum is that we do \textit{not} require the identity law $\wsum{\dist}{\fun . a} = a$ (which is implied by the Dirac law). This is crucial for our instances. For example, this law does not hold in \pcOL\ because its weighted sum requires disjoint outcome spaces.

\textit{Outcome Logic} \cite{ol} (later extended to outcome separation logic \cite{osl}) generalizes Hoare logic from predicates over individual states to predicates on collections of outcomes, leading to a general logical framework that can be instantiated for correctness, incorrectness and probabilistic reasoning. Their logic is parametric in an \textit{execution model} which is a monad on sets together with a partial commutative monoid $\oplus$ that commutes with the bind of the monad. The $\oplus$ operation then gives rise to a generic outcome conjunction. The main difference from our weighted $\wsumfn$ is that $\oplus$ is not weighted. It would be interesting to study whether outcome logic forms a general pRA instance by ignoring the weights of the weighted sum--this might allow the use of the pRA framework for incorrectness and outcome-based reasoning. 
In a later version, outcome logic was generalized to semirings to support a weighted $\oplus$ \cite{ol2}. The main difference from our construction is again the identity law, which must hold for them. In particular, despite the name, \pcOL\ is \textit{not} an instance of outcome logic. 

Similar to our lifting-based wp (\autoref{sec:lifting-template}), Aguirre \emph{et al.}~\cite{aguirreanddeepak} observe that adequacy for lifted assertions and triples can be established generically, relying on only a few properties of the lifting. However, unlike our pRA framework, that work focuses exclusively on lifting-based logics, does not support separation of resources, and it uses a very different technical approach based on quasi-Borel spaces.

In concurrent work, Li \emph{et al.} developed \textit{Fibered Separation Logic} (FSL) \cite{FSL}. Their generalization is orthogonal to our pRA framework: FSL provides a general construction for lifting assertions over values to assertions over computations for a chosen effect monad (e.g. probabilities), and obtains a general wp for them. They do not consider a modality for weighted resource decomposition. In the future, it would be interesting to explore whether both generalizations can be combined.

Related to our \Amaryllis\ +\ \Tachis\ instance, \textit{Elton} \cite{elton} incorporates distributional assertions into \Eris\ by introducing the concept of \textit{delayed sampling} which allows delaying the decision on how to distribute error credits. A sampled value is retained symbolically until the user decides to distribute the credits over it. Compared to our instance, they can handle possibly diverging programs and higher-order ghost state, but do not support combining distributional assertions or conditioning. \\

\textbf{AI Use.} The mechanization of the results was carried out by Codex and Claude Code. We carefully checked that the claims of the paper are mechanized correctly. In addition, we used AI to test different constructions before settling on our pRA and instance definitions. 
\newpage

\section*{Data Availability Statement}

All of our results are mechanized. The pRA framework and \genlogic\ are implemented in both Rocq and Lean. Because Rocq does not have an established measure-theory library, the notion of an admissible index class is only implemented abstractly (some structure that has a Dirac, reindexing and a fusion operation and satisfies the closure laws, with instances for discrete + finite distributions). Lean contains the full framework. We provide a Rocq mechanization for the instances for \Amaryllis~ \cite{amaryllis}, \Eris~ \cite{eris}, probabilistic relational couplings \cite{prhl}, \Tachis~ \cite{tachis}, and the \Amaryllis\ + \Tachis\ combination. We provide a Lean mechanization for the instances for  \BaSL~ \cite{basl}, \Bluebell~ \cite{bluebell}, \Lilac~ \cite{lilac}, and \pcOL~\cite{pcol}. 

\printbibliography

\ifdefined\includeappendix
  \clearpage
  \appendix

\section{Primitive Rules for the pC-Modality and the Frameable Modality}
\label{app:modality-rules}

For $\dist\in\distrclass(A)$, the bound variable $i$ ranges over $A$.
All distribution indices belong to $\distrclass$; $\Phi,\Psi$ range over
families of assertions and $\phi$ over pure propositions.
For discrete $\dist$, $\aeall{\dist}{i}\phi(i)$ means
$\forall i\in\supp(\dist).\ \phi(i)$.

\subsection{The pC-Modality}

\begin{mathpar}
  \inferrule*[lab=pC-mono]
    {\aeall{\dist}{i}\bigl(\Phi(i)\proves\Psi(i)\bigr)}
    {\ccomb{\dist}{i}{\Phi(i)}\proves\ccomb{\dist}{i}{\Psi(i)}}
  \and
  \inferrule*[lab=pC-intro]{}
    {\rulelabel[app-rule]{pC-intro}\ownM{\wsum{\dist}{\kernel}}\proves
      \ccomb{\dist}{i}{\ownM{\kernel(i)}}}
  \and
  \inferrule*[lab=pC-elim]{}
    {\ccomb{\dist}{i}{\ownM{\kernel(i)}}\proves
      \exists\kernel'.\ \purefact{\aeall{\dist}{i}\kernel(i)\oraorder\kernel'(i)}
      \land\ownM{\wsum{\dist}{\kernel'}}}
  \and
  \inferrule*[lab=pC-Dirac]{}
    {\ccomb{\dirac{i}}{j}{\Phi(j)}\provesIff\Phi(i)}
  \and
  \inferrule*[lab=pC-reindex]{f\text{ injective and bimeasurable}}
    {\rulelabel[app-rule]{pC-reindex}\ccomb{\pushforward{f}{\dist}}{j}{\Phi(j)}\proves
      \ccomb{\dist}{i}{\Phi(f(i))}}
  \and
  \inferrule*[lab=pC-fuse]{\dist\text{ discrete}}
    {\rulelabel[app-rule]{pC-fuse}\ccomb{\dist}{i}{\ccomb{\distB(i)}{j}{\Phi(i,j)}}\provesIff
      \ccomb{\dist\fuse\distB}{(i,j)}{\Phi(i,j)}}
  \and
  \inferrule*[lab=pC-skolem]{X\ne\emptyset}
    {\ccomb{\dist}{i}{\exists x\in X.\ \Phi(x,i)}\provesIff
      \exists f:A\to X.\ \ccomb{\dist}{i}{\Phi(f(i),i)}}
\and
  \inferrule*[lab=pC-pure]{}
    {\ccomb{\dist}{i}{\purefact{\phi(i)}}\proves
      \purefact{\aeall{\dist}{i}\phi(i)}}
\and
  \inferrule*[lab=pC-later]{}
    {\ccomb{\dist}{i}{\later\Phi(i)}\proves
      \later\bigl(\ccomb{\dist}{i}{\Phi(i)}\bigr)}
\and
  \inferrule*[lab=pC-frame-general]{}
    {\rulelabel[app-rule]{pC-frame-general}\mfble{P}\sepand\bigl(\ccomb{\dist}{i}{\Phi(i)}\bigr)\proves
      \ccomb{\dist}{i}{\bigl(\mfble{P}\sepand\Phi(i)\bigr)}}
  \and
  \inferrule*[lab=pC-frameable]{}
    {\ccomb{\dist}{i}{\mfble{\Phi(i)}}\proves
      \mfble{\bigl(\ccomb{\dist}{i}{\Phi(i)}\bigr)}}
\end{mathpar}

\subsection{The Frameable Modality}

\begin{mathpar}
  \inferrule*[lab=frameable-mono]{P\proves Q}
    {\mfble{P}\proves\mfble{Q}}
  \and
  \inferrule*[lab=frameable-elim]{}{\mfble{P}\proves P}
  \and
  \inferrule*[lab=frameable-idem]{}
    {\mfble{(\mfble{P})}\provesIff\mfble{P}}
  \and
  \inferrule*[lab=frameable-pure]{}
    {\mfble{\purefact{\phi}}\provesIff\purefact{\phi}}
  \and
  \inferrule*[lab=frameable-unit]{}
    {\mfble{\ownM{\munit}}\provesIff\ownM{\munit}}
  \and
  \inferrule*[lab=frameable-and]{}
    {\mfble{(P\land Q)}\provesIff\mfble{P}\land\mfble{Q}}
  \and
  \inferrule*[lab=frameable-or]{}
    {\mfble{(P\lor Q)}\provesIff\mfble{P}\lor\mfble{Q}}
  \and
  \inferrule*[lab=frameable-forall]{}
    {\mfble{(\forall x.\ \Phi(x))}\provesIff\forall x.\ \mfble{\Phi(x)}}
  \and
  \inferrule*[lab=frameable-exists]{}
    {\mfble{(\exists x.\ \Phi(x))}\provesIff\exists x.\ \mfble{\Phi(x)}}
  \and
  \inferrule*[lab=frameable-sep]{}
    {\mfble{P}\sepand\mfble{Q}\proves\mfble{(P\sepand Q)}}
\end{mathpar}
 
\clearpage
\section{Rules for the Coupling Instance}
\label{app:coupling-rules}

\begin{figure}[!htp]
\centering
\begin{mathpar}
 \inferrule{c\text{ reducible}}{\dirac{c}\couplsteps\specstep(c)}
 \and
 \inferrule{\forall i.\ \pconfig_i\couplsteps\pconfig'_i}
   {\sum_i\dist(i)\,\pconfig_i\couplsteps\sum_i\dist(i)\,\pconfig'_i}
\end{mathpar}
\begin{mathpar}
 \inferrule*[lab=spec-equiv]{\pconfig\couplsteps\pconfig'}
   {\spec{\pconfig}\provesIff\spec{\pconfig'}}
 \and
 \inferrule*[lab=spec-excl]{}
   {\spec{\pconfig}\sepand\spec{\pconfig'}\proves\False}
 \and
 \inferrule*[lab=spec-couple]{\pconfig=\sum_i\dist(i)\,\kernel(i)}
   {\spec{\pconfig}\proves\ccomb{\dist}{i}{\spec{\kernel(i)}}}
 \and
 \inferrule*[lab=spec-update]{}{(\pvs\spec{\pconfig})\proves\spec{\pconfig}}
 \and
 \inferrule*[lab=coupl-frame]{}
   {P\sepand(\ccomb{\dist}{i}{\Phi(i)})\proves\ccomb{\dist}{i}{(P\sepand\Phi(i))}}
\end{mathpar}
\begin{mathpar}
 \inferrule*[lab=rwp-val]{}{\Psi(v,\sres)\proves\rwp{v}{\termpconfig{\sres}}{\Psi}}
 \and
 \inferrule*[lab=rwp-mono]{\forall v,\sres.\ \Psi(v,\sres)\proves\Psi'(v,\sres)}
   {\rwp{e}{\pconfig}{\Psi}\proves\rwp{e}{\pconfig}{\Psi'}}
 \and
 \inferrule*[lab=rwp-frame]{}
   {\rwp{e}{\pconfig}{\Psi}\sepand P\proves\rwp{e}{\pconfig}{v,\sres.\ \Psi(v,\sres)\sepand P}}
 \and
 \inferrule*[lab=rwp-wand]{}
   {\rwp{e}{\pconfig}{\Psi}\sepand(\forall v,\sres.\ \Psi(v,\sres)\wand\Psi'(v,\sres))
     \proves\rwp{e}{\pconfig}{\Psi'}}
 \and
 \inferrule*[lab=rwp-bind]{}
   {\rwp{e}{\pconfig}{v,\sres.\ \rwp{\fillctx K[v]}{\fillctx K'[\termpconfig{\sres}]}{\Psi}}
     \proves\rwp{\fillctx K[e]}{\fillctx K'[\pconfig]}{\Psi}}
 \and
 \inferrule*[lab=rwp-seq]{}
   {
    \rwp{e}{\pconfig}{\Phi}\sepand
      (\forall v,\sres.\ \Phi(v,\sres)\wand
        \rwp{\fillctx K[v]}{\fillctx K'[\termpconfig{\sres}]}{\Psi})\\
    \proves\rwp{\fillctx K[e]}{\fillctx K'[\pconfig]}{\Psi}
    }
 \and
 \inferrule*[lab=rwp-left]{}
   {\wpre{e}{v.\ \rwp{v}{\pconfig}{\Psi}}\proves\rwp{e}{\pconfig}{\Psi}}
 \and
 \inferrule*[lab=rwp-elim]{}
   {\spec{\pconfig}\sepand\rwp{e}{\pconfig}{\Psi}\proves
     \wpre{e}{v.\ \exists\sres.\ \spec{\termpconfig{\sres}}\sepand\Psi(v,\sres)}}
\end{mathpar}
\caption{User-facing rules for exact \Coupl: specification ownership and relational composition.
  Standard \genlogic\ rules are omitted; equivalent specializations are consolidated.
  $\pconfig,\kernel(i)\in\Dist(\Cfgs)$, $\sres\in\Dist(\Vals\times\States)$;
  $K,K'$ are evaluation contexts of the respective languages.
  $\couplsteps$ is the reflexive--transitive closure of the two rules at the top:
  $\pconfig\couplsteps\pconfig'$ if $\pconfig'$ results from $\pconfig$ by specification steps.
  We assume the context rule $\specstep(\fillctx K[e],\sigma)=\fillctx K[\specstep(e,\sigma)]$ for reducible $(e,\sigma)$.}
\label{fig:coupl-exact-rules}
\end{figure}

\begin{figure}[p]
\ContinuedFloat
\centering
\[
 \couplsupport{Q}(v,\sres)\eqdef
   \purefact{\forall(w,\sigma)\in\supp(\sres).\ Q(v,w,\sigma)}
\]
\begin{mathpar}
 \inferrule*[lab=rwp-equiv]{\pconfig\couplsteps\pconfig'}
   {\rwp{e}{\pconfig'}{\Psi}\proves\rwp{e}{\pconfig}{\Psi}}
 \and
 \inferrule*[lab=rwp-split]{\pconfig=\sum_i\dist(i)\,\kernel(i)}
   {(\forall i\in\supp(\dist).\ \rwp{i}{\kernel(i)}{\Psi})\proves\rwp{\Sample{\dist}}{\pconfig}{\Psi}}
 \and
 \inferrule*[lab=rwp-sample-left]{}
   {(\forall i\in\supp(\dist).\ \rwp{i}{\pconfig}{\Psi})\proves\rwp{\Sample{\dist}}{\pconfig}{\Psi}}
 \and
 \inferrule*[lab=rwp-sample-kernel]
   {\sres=\sum_i\dist(i)\,\sres_i\\
    \forall i\in\supp(\dist),\,(w,\sigma)\in\supp(\sres_i).\ Q(i,w,\sigma)}
   {\proves\rwp{\Sample{\dist}}{\termpconfig{\sres}}{\couplsupport{Q}}}
 \and
 \inferrule*[lab=rwp-sample-transport]
   {\pushforward{g}{\dist}=\dist'\\
    \forall i\in\supp(\dist).\ Q(i,\tau(g(i)))}
   {\proves\rwp{\Sample{\dist}}{\termpconfig{\pushforward{\tau}{\dist'}}}{\couplsupport{Q}}}
 \and
 \inferrule*[lab=rwp-sample-right]
   {\pconfig\couplsteps\termpconfig{\sres}\\
    \forall(w,\sigma)\in\supp(\sres).\ Q(v,w,\sigma)}
   {\proves\rwp{v}{\pconfig}{\couplsupport{Q}}}
 \and
 \inferrule*[lab=rwp-uniform-perm]
   {\dist=\Unif{\{0,\ldots,N\}}\qquad g\text{ a permutation of }\{0,\ldots,N\}}
   {(\forall i\le N.\ \rwp{i}{\termpconfig{\dirac{\tau(g(i))}}}{\Psi})
    \proves\rwp{\Sample{\dist}}{\termpconfig{\pushforward{\tau}{\dist}}}{\Psi}}
 \and
 \inferrule*[lab=rwp-uniform-values]
   {\dist=\Unif{\{0,\ldots,N\}}\qquad g\text{ a permutation of }\{0,\ldots,N\}}
   {(\forall i\le N.\ \Psi(i,\dirac{\tau(g(i))}))
    \proves\rwp{\Sample{\dist}}{\termpconfig{\pushforward{\tau}{\dist}}}{\Psi}}
\end{mathpar}
\caption[]{Exact \Coupl\ (continued): coupling and sampling.
 $\Sample{\dist}$ steps to the value $i$ with probability $\dist(i)$ without changing the state.
 $\tau:J\to\Vals\times\States$; $Q(v,\tau(j))$ abbreviates $Q(v,w,\sigma)$ for $\tau(j)=(w,\sigma)$.
 The variant of \rulename{rwp-split} with $\pconfig\couplsteps\sum_i\dist(i)\,\kernel(i)$ follows with \rulename{rwp-equiv}.
}
\end{figure}

\begin{figure}[p]
\ContinuedFloat
\centering
\begin{mathpar}
 \inferrule*[lab=rwp-transform]
   {\forall\Phi.\ \wpre{e'}{\Phi}\proves\wpre{e}{\Phi}\qquad\pconfig\couplsteps\pconfig'}
   {\rwp{e'}{\pconfig'}{\Psi}\proves\rwp{e}{\pconfig}{\Psi}}
 \and
 \inferrule*[lab=rwp-transform-equiv]
   {\forall\Phi.\ \wpre{e'}{\Phi}\provesIff\wpre{e}{\Phi}\qquad\pconfig\couplsteps\pconfig'}
   {\rwp{e'}{\pconfig'}{\Psi}\provesIff\rwp{e}{\pconfig}{\Psi}}
 \and
 \inferrule*[lab=rwp-pure]{e\notin\Val\qquad e\couplpure e'\qquad\pconfig\couplsteps\pconfig'}
   {\later\rwp{e'}{\pconfig'}{\Psi}\proves\rwp{e}{\pconfig}{\Psi}}
 \and
 \inferrule*[lab=rwp-right]{c\couplhead c'}
   {\rwp{e}{\dirac{c'}}{\Psi}\proves\rwp{e}{\dirac{c}}{\Psi}}
 \and
 \inferrule*[lab=rwp-load-left]{}
   {\couplpt\ell q v\sepand\later(\couplpt\ell q v\wand\rwp{v}{\pconfig}{\Psi})
    \proves\rwp{\couplread\ell}{\pconfig}{\Psi}}
 \and
 \inferrule*[lab=rwp-store-left]{}
   {\couplpt\ell1v\sepand\later(\couplpt\ell1w\wand\rwp{\TT}{\pconfig}{\Psi})
    \proves\rwp{\couplwrite\ell w}{\pconfig}{\Psi}}
 \and
 \inferrule*[lab=rwp-alloc-left]{\mval(q)}
   {(\forall\ell.\ \couplpt\ell q v\wand\rwp{\ell}{\pconfig}{\Psi})
    \proves\rwp{\Alloc v}{\pconfig}{\Psi}}
 \and
 \inferrule*[lab=rwp-free-left]{}
   {\couplpt\ell1v\sepand\later\rwp{\TT}{\pconfig}{\Psi}
    \proves\rwp{\couplfree\ell}{\pconfig}{\Psi}}
 \and
 \inferrule*[lab=rwp-load-right]{\couplheapget\sigma\ell=v}
   {\rwp{e}{\dirac{(v,\sigma)}}{\Psi}\proves\rwp{e}{\dirac{(\couplread\ell,\sigma)}}{\Psi}}
 \and
 \inferrule*[lab=rwp-store-right]{\couplheapget\sigma\ell=v}
   {\rwp{e}{\dirac{(\TT,\couplheapset\sigma\ell w)}}{\Psi}
    \proves\rwp{e}{\dirac{(\couplwrite\ell w,\sigma)}}{\Psi}}
 \and
 \inferrule*[lab=rwp-store]{\couplheapget\sigma{\ell'}=v'}
   {
    \couplpt\ell1v\sepand\later(\couplpt\ell1w\wand
      \rwp{\TT}{\dirac{(\TT,\couplheapset\sigma{\ell'}{w'})}}{\Psi})\\
    \proves\rwp{\couplwrite\ell w}{\dirac{(\couplwrite{\ell'}{w'},\sigma)}}{\Psi}
    }
\end{mathpar}
\caption[]{Exact \Coupl\ (continued): transformations and heap operations.
 $e\couplpure e'$ is a deterministic pure step; $c\couplhead c'$ is a deterministic specification head step.
 $q$ is a discardable fraction, with $1$ denoting full ownership;
 $\couplheapget\sigma\ell=v$ means that $\ell$ is allocated and contains $v$.}
\end{figure}

\begin{figure}[p]
\ContinuedFloat
\centering
\[
 e_b\eqdef\couplpick{b}{e_{\True}}{e_{\False}},\qquad
 e'_b\eqdef\couplpick{b}{e'_{\True}}{e'_{\False}},\qquad
 r\eqdef\couplrecv f x{e_0}
\]
\begin{mathpar}
 \inferrule*[lab=rwp-if-left]{}
   {\rwp{e_b}{\pconfig}{\Psi}\proves
    \rwp{\If b then e_{\True} \Else e_{\False}}{\pconfig}{\Psi}}
 \and
 \inferrule*[lab=rwp-if-right]{}
   {\rwp{e}{\dirac{(e'_b,\sigma)}}{\Psi}\proves
    \rwp{e}{\dirac{(\If b then e'_{\True} \Else e'_{\False},\sigma)}}{\Psi}}
 \and
 \inferrule*[lab=rwp-if]{}
   {\rwp{e_b}{\dirac{(e'_b,\sigma)}}{\Psi}\proves
    \rwp{\If b then e_{\True} \Else e_{\False}}
      {\dirac{(\If b then e'_{\True} \Else e'_{\False},\sigma)}}{\Psi}}
 \and
 \inferrule*[lab=rwp-rec]{}
   {\later\rwp{r}{\pconfig}{\Psi}\proves\rwp{\couplrec f x{e_0}}{\pconfig}{\Psi}}
 \and
 \inferrule*[lab=rwp-beta]{}
   {\later\rwp{\couplsubst{\couplsubst{e_0}{r}{f}}{v}{x}}{\pconfig}{\Psi}
    \proves\rwp{r\,v}{\pconfig}{\Psi}}
 \and
 \inferrule*[lab=rwp-binop]{\couplevalop{o}{v_1}{v_2}=v}
   {\later\rwp{v}{\pconfig}{\Psi}\proves\rwp{\couplbinop{v_1}{o}{v_2}}{\pconfig}{\Psi}}
 \and
 \inferrule*[lab=rwp-let-val]{}
   {\later^2\rwp{\couplsubst{e}{v}{x}}{\pconfig}{\Psi}
    \proves\rwp{\Let x=v in e}{\pconfig}{\Psi}}
 \and
 \inferrule*[lab=rwp-seq-val]{}
   {\later^2\rwp{e}{\pconfig}{\Psi}\proves\rwp{v;e}{\pconfig}{\Psi}}
\end{mathpar}
\begin{mathpar}
 \inferruleleft{rwp-if-general}
   {e\notin\Val\qquad e\couplpure e_b\qquad
    \pconfig\couplsteps\couplpick{b}{\pconfig_{\True}}{\pconfig_{\False}}}
   {
    {\begin{gathered}
    (\purefact{b=\True}\wand\rwp{e_{\True}}{\pconfig_{\True}}{\Psi})\\
    {}\land(\purefact{b=\False}\wand\rwp{e_{\False}}{\pconfig_{\False}}{\Psi})\\
    \proves\rwp{e}{\pconfig}{\Psi}
    \end{gathered}}
   }
\end{mathpar}
\begin{mathpar}
 \inferrule*[lab=rwp-Bernoulli]{0<p<1}
   {(\forall b.\ \Psi(b,\dirac{(b,\sigma)}))\proves
    \rwp{\couplsample{p}}{\dirac{(\couplsample{p},\sigma)}}{\Psi}}
 \and
 \inferrule*[lab=rwp-Bernoulli-right]{0<p<1\qquad\sres=\sum_b\Ber{p}(b)\dirac{(b,\sigma)}}
   {\rwp{e}{\termpconfig{\sres}}{\Psi}\proves\rwp{e}{\dirac{(\couplsample{p},\sigma)}}{\Psi}}
\end{mathpar}
\caption[]{Exact \Coupl\ (continued): conditionals, pure computation, and Bernoulli sampling.
 Right Bernoulli parameters must be representable in the specification language.
 The pHeapLang primitives $\couplsample{p}$ for $0<p<1$ and $\coupldiscrete{\dist}$ for $\dist\in\Dist(\mathbb N)$
 are instances of $\Sample{\Ber{p}}$ and $\Sample{\dist}$, respectively.
 Bernoulli transport uses \rulename{rwp-sample-transport} and \rulename{rwp-equiv}.
 $b$ ranges over Booleans. In \rulename{rwp-if-general}, the left-only rule sets
 $\pconfig_{\True}=\pconfig_{\False}=\pconfig$; the right-only rule sets
 $e_{\True}=e_{\False}=e$ and drops the left-step premises.}
\end{figure}

\clearpage

\begin{figure}[p]
\centering
\[
 \varepsilon,\varepsilon',\gamma(i)\in[0,\infty]
\]
\begin{mathpar}
 \inferrule*[lab=err-zero]{}{\errc0\provesIff\True}
 \and
 \inferrule*[lab=err-split]{}{\errc{\varepsilon+\varepsilon'}\provesIff\errc\varepsilon\sepand\errc{\varepsilon'}}
 \and
 \inferrule*[lab=err-weaken]{\varepsilon\le\varepsilon'}{\errc{\varepsilon'}\proves\errc\varepsilon}
 \and
 \inferrule*[lab=err-expect]{}{\errc{\expec{\dist}{\gamma}}\proves\ccomb{\dist}{i}{\errc{\gamma(i)}}}
 \and
 \inferrule*[lab=err-constant]{}{\errc\varepsilon\proves\ccomb{\dist}{i}{\errc\varepsilon}}
 \and
 \inferrule*[lab=spec-err-equiv]{\pconfig\couplsteps\pconfig'}
   {\spec\pconfig\provesIff\spec{\pconfig'}}
 \and
 \inferrule*[lab=spec-err-couple]
   {\pconfig=\sum_i\dist(i)\,\kernel(i)\qquad\expec{\dist}{\gamma}\le\varepsilon}
   {\spec\pconfig\sepand\errc\varepsilon\proves
    \ccomb{\dist}{i}{(\spec{\kernel(i)}\sepand\errc{\gamma(i)})}}
 \and
\and
 \inferrule*[lab=spec-err-update]{}
   {(\pvs(\spec\pconfig\sepand\errc\varepsilon))\proves\spec\pconfig\sepand\errc\varepsilon}
 \and
 \inferrule*[lab=wp-error]{}{\errc1\proves\awp{e}{\Phi}}
 \and
 \inferrule*[lab=wp-error-val]{}{\awp{v}{\Phi}\proves\errc1\lor\Phi(v)}
 \and
 \inferrule*[lab=rwp-error]{}{\errc1\proves\arwp{e}{\pconfig}{\Psi}}
\end{mathpar}
\[
 \arwp{e}{\pconfig}{\Psi}\eqdef
 \forall K.\ \spec{\fillctx K[\pconfig]}\wand
 \awp{e}{v.\ (\exists\sres.\ \spec{\fillctx K[\termpconfig{\sres}]}\sepand\Psi(v,\sres))\lor\errc1}
\]
\begin{mathpar}
 \inferrule*[lab=rwp-err-val]{}{\Psi(v,\sres)\proves\arwp{v}{\termpconfig{\sres}}{\Psi}}
 \and
 \inferrule*[lab=rwp-err-mono]{\forall v,\sres.\ \Psi(v,\sres)\proves\Psi'(v,\sres)}
   {\arwp{e}{\pconfig}{\Psi}\proves\arwp{e}{\pconfig}{\Psi'}}
 \and
 \inferrule*[lab=rwp-err-frame]{}
   {\arwp{e}{\pconfig}{\Psi}\sepand P\proves\arwp{e}{\pconfig}{v,\sres.\ \Psi(v,\sres)\sepand P}}
 \and
 \inferrule*[lab=rwp-err-bind]{}
   {\arwp{e}{\pconfig}{v,\sres.\ \arwp{\fillctx K[v]}{\fillctx K'[\termpconfig{\sres}]}{\Psi}}
    \proves\arwp{\fillctx K[e]}{\fillctx K'[\pconfig]}{\Psi}}
 \and
 \inferrule*[lab=rwp-err-left]{}
   {\awp{e}{v.\ \arwp{v}{\pconfig}{\Psi}\lor\errc1}\proves\arwp{e}{\pconfig}{\Psi}}
 \and
 \inferrule*[lab=rwp-err-equiv]{\pconfig\couplsteps\pconfig'}
   {\arwp{e}{\pconfig'}{\Psi}\proves\arwp{e}{\pconfig}{\Psi}}
 \and
 \inferrule*[lab=rwp-err-transform]{\forall\Phi.\ \awp{e'}{\Phi}\proves\awp{e}{\Phi}}
   {\arwp{e'}{\pconfig}{\Psi}\proves\arwp{e}{\pconfig}{\Psi}}
 \and
 \inferrule*[lab=rwp-err-elim]{}
   {\spec\pconfig\sepand\arwp{e}{\pconfig}{\Psi}\proves
    \awp{e}{v.\ (\exists\sres.\ \spec{\termpconfig{\sres}}\sepand\Psi(v,\sres))\lor\errc1}}
\end{mathpar}
\caption{User-facing rules for approximate \Coupl: credits and cutoff.
 Here $\spec\pconfig$ owns the specification at zero credit, $\errc\varepsilon$ owns error credit,
 and $\awp{e}{\Phi}$ uses cutoff $\errc1$.
 Expectations are extended nonnegative expectations; 
Standard \genlogic\ rules are omitted.
 }
\label{fig:coupl-approx-rules}
\end{figure}

\begin{figure}[p]
\ContinuedFloat
\centering
\begin{mathpar}
 \inferrule*[lab=rwp-couple-err]
   {\pconfig=\sum_i\dist(i)\,\kernel(i)\qquad\expec{\dist}{\gamma}\le\varepsilon}
   {\errc\varepsilon\sepand(\forall i.\ \errc{\gamma(i)}\wand\arwp{i}{\kernel(i)}{\Psi})
    \proves\arwp{\Sample{\dist}}{\pconfig}{\Psi}}
 \and
\and
 \inferrule*[lab=rwp-couple-cutoff]
   {\pconfig=\sum_i\dist(i)\,\kernel(i)\\
    \expec{\dist}{\gamma}\le\varepsilon\qquad
    \forall i\notin G.\ \errc{\gamma(i)}\proves\errc1}
   {\errc\varepsilon\sepand(\forall i\in G.\ \arwp{i}{\kernel(i)}{\Psi})
    \proves\arwp{\Sample{\dist}}{\pconfig}{\Psi}}
\end{mathpar}
\[
\begin{gathered}
 N'\le N,\quad U=\Unif{\{0,\ldots,N\}},\quad U'=\Unif{\{0,\ldots,N'\}},
 \quad\varepsilon=\frac{N-N'}{N+1},\\
 \sres=\pushforward\tau{U'},\qquad
 \sres_i=\begin{cases}\dirac{\tau(i)}&i\le N',\\\sres&i>N',\end{cases}
 \qquad\tau:\{0,\ldots,N'\}\to\Vals\times\States.
\end{gathered}
\]
\begin{mathpar}
 \inferrule*[lab=rwp-uniform-cutoff]{}
   {\errc\varepsilon\sepand(\forall i\le N'.\ \arwp{i}{\termpconfig{\sres_i}}{\Psi})
    \proves\arwp{\Sample{U}}{\termpconfig{\sres}}{\Psi}}
 \and
 \inferrule*[lab=rwp-uniform-approx]{}
   {\errc\varepsilon\sepand(\forall i\le N'.\ \arwp{i}{\termpconfig{\dirac{\tau(i)}}}{\Psi})
    \proves\arwp{\Sample{U}}{\termpconfig{\sres}}{\Psi}}
 \and
 \inferrule*[lab=rwp-uniform-approx-values]{}
   {\errc\varepsilon\sepand(\forall i\le N'.\ \Psi(i,\dirac{\tau(i)}))
    \proves\arwp{\Sample{U}}{\termpconfig{\sres}}{\Psi}}
\end{mathpar}
\caption[]{Approximate \Coupl\ (continued): coupling and uniform sampling with different bounds.
 $G\subseteq I$ is the set of good branches. The variants with
 $\pconfig\couplsteps\sum_i\dist(i)\,\kernel(i)$ follow with \rulename{rwp-err-equiv}.
 The uniform rules use a terminal right obligation, exposed from a specification sampler by \rulename{rwp-err-equiv}.}
\end{figure}
\clearpage

\begin{theorem}[Approximate Relational Adequacy]
\label{thm:coupling-approx-adequacy}
Let $r\in A$ be valid with $\ownM{(r,(\munit,0))}\proves\stateinterp(\sigma)$, let $\pconfig\in\Dist(\Cfgs)$, and let $\varepsilon\in\Real_{\ge0}$.
For $\Theta\subseteq\Val\times\Vals$, write $\Theta(v)\eqdef\{w\mid(v,w)\in\Theta\}$ and $\Theta[X]\eqdef\bigcup_{v\in X}\Theta(v)$.
If
\[
  \errc{\varepsilon}\proves\arwp{e}{\pconfig}{v,\sres.\ \purefact{\supp(\sres)\subseteq\Theta(v)\times\States}},
\]
then, for all $\pathStep{(e,\sigma)}{n}{\rho}$ and $X\subseteq\Val$,
\[
  \rho(\{\pi\mid e_\pi\in X\})\le\specout(\pconfig)(\Theta[X])+\varepsilon.
\]
\end{theorem}
 
\section{Conditioning and Credit Decomposition for Quicksort}
\label{app:amaryllis-tachis}

We give the detailed conditioning argument for the combination of \Amaryllis\ and expected time credits. We write $\qsarray{\ell}{X}$ for ownership of an array whose contents are described by the list-valued random variable $X$; for a fixed length $n$, this abbreviates $\Sep_{i=0}^{n-1}(\ell\Ptradd i)\mapsto X_i$. The assertion $\sure{X=Y}$ states that $X=Y$ almost surely. All distributions below are finite.

\textbf{Required \Amaryllis{} rules.} The generic \ccmodality\ rules are given in \autoref{app:modality-rules}. The argument also uses the following properties of \Amaryllis's almost-sure equalities and array assertions~\cite{amaryllis}. The array rules are derived from corresponding points-to rules.
\begin{mathpar}
  \inferrule*[lab=sure-persistent]{}
    {\rulelabel{sure-persistent}\sure{X=Y}\proves\always\sure{X=Y}}
  \and
  \inferrule*[lab=sure-map]{}
    {\rulelabel{sure-map}\sure{X=Y}\proves\sure{g(X)=g(Y)}}
  \and
  \inferrule*[lab=array-subst]{}
    {\rulelabel{array-subst}\sure{X=Y}\sepand\qsarray{\ell}{X}\proves\qsarray{\ell}{Y}}
  \and
  \inferrule*[lab=array-frameable]{}
    {\rulelabel{array-frameable}\qsarray{\ell}{X}\proves\mfble{\qsarray{\ell}{X}}}
  \and
  \inferrule*[lab=array-str-convex]{}
    {\rulelabel{array-str-convex}\ccomb{\mu}{i}{\bigl(\Phi(i)\sepand\qsarray{\ell}{X}\bigr)}
     \proves\qsarray{\ell}{X}\sepand\bigl(\ccomb{\mu}{i}{\Phi(i)}\bigr)}
\end{mathpar}
In the array rules, $X$ and $Y$ describe arrays of the same fixed length; $g$ is a deterministic function on the values of the random variables. The rules \autoref{rule:sure-persistent}, \autoref{rule:sure-map}, \autoref{rule:array-subst}, and \autoref{rule:array-frameable} are derived in \genlogic. The rule \autoref{rule:array-str-convex} is not derived in \genlogic: it relies on the additional \Amaryllis\ rule \hyperlink{cite.0@amaryllis}{\rulename{pointsto-str-convex}}, lifted to arrays. This \textit{strong convexity} property allows the array assertion to be pulled out of the \ccmodality. Together with \autoref{rule:array-frameable} and the generic \autoref{app-rule:pC-frame-general}, it allows moving array ownership in either direction across the modality.

We also use \Amaryllis's characterization of distributional assertions, which is derived in \genlogic:
\begin{mathpar}
  \inferruleleft{c-intro}{}
    {\rulelabel{c-intro}\distAs{X}{\mu}\provesIff\ccomb{\mu}{v}{\sure{X=v}}}
\end{mathpar}
The forward direction follows by decomposing the resource using \autoref{app-rule:pC-intro}; the reverse direction combines the branchwise equalities to recover the distribution of $X$. This characterization connects the generic \ccmodality\ to \Amaryllis's distributional assertions. \\

\textbf{Conditioning on the pivot: The concrete derivation}
\begin{lemma}[Conditioning a uniformly permuted array]
\label{lem:uniform-array-condition}
For a list of integers $\vec{x}$ and a list-valued random variable $X$, let $\nu=\Unif{\qsperms{\vec{x}}}$. Then
\[
  \distAs{X}{\nu}\sepand\qsarray{\ell}{X}
  \provesIff
  \ccomb{\nu}{\vec{y}}{\bigl(\sure{X=\vec{y}}\sepand\qsarray{\ell}{X}\bigr)}.
\]
Here $\sure{X=\vec{y}}$ states that $X=\vec{y}$ almost surely.
\end{lemma}
\begin{proof}
By \autoref{rule:c-intro}, $\distAs{X}{\nu}$ is equivalent to $\ccomb{\nu}{\vec{y}}{\sure{X=\vec{y}}}$. For the forward direction, \autoref{rule:array-frameable} and \autoref{app-rule:pC-frame-general} move $\qsarray{\ell}{X}$ into the \ccmodality. For the reverse direction, \autoref{rule:array-str-convex} pulls $\qsarray{\ell}{X}$ out of the modality, and \autoref{rule:c-intro} in reverse recovers $\distAs{X}{\nu}$. Both directions retain the same random variable $X$.
\end{proof}

The combined logic lets us choose when to decompose the credits. For a nonempty array $\vec{x}$ of distinct entries, let $S$ be the set of its entries, and write $\nu=\Unif{\qsperms{\vec{x}}}$, $\mu=\Unif{S}$, and $\kernel(v)=\Unif{\qsperms{S\setminus\{v\}}}$. These distributions satisfy $\nu=\pushforward{f}{(\mu\fuse\kernel)}$ for the injective function $f(v,\vec{y})=\pathcons{v}{\vec{y}}$: a uniform permutation consists of a uniformly distributed first element followed by a uniform permutation of the remaining entries. Let $X$ be the random variable from the shuffle postcondition, and write $X'$ for $X$ without its first element. Let $c:S\to\Real_{\ge0}$ specify the credits $c(v)$ for the branch with pivot $v$, with $\expec{\mu}{c}=b$. We can then derive:
\[
\begin{alignedat}{2}
  &\expc{b}\sepand\distAs{X}{\nu}\sepand\qsarray{\ell}{X}
  \\
  &\provesIff\expc{b}\sepand
    \bigl(\ccomb{\nu}{\vec{y}}{\bigl(\sure{X=\vec{y}}\sepand\qsarray{\ell}{X}\bigr)}\bigr)
    &&\quad\text{(\autoref{lem:uniform-array-condition})}
  \\
  &\proves\expc{b}\sepand
    \bigl(\ccomb{\mu\fuse\kernel}{(v,\vec{y})}{\bigl(\sure{X=\pathcons{v}{\vec{y}}}\sepand\qsarray{\ell}{X}\bigr)}\bigr)
    &&\quad\text{(\autoref{app-rule:pC-reindex})}
  \\
  &\provesIff\expc{b}\sepand
    \bigl(\ccomb{\mu}{v}{\ccomb{\kernel(v)}{\vec{y}}{\bigl(\sure{X=\pathcons{v}{\vec{y}}}\sepand\qsarray{\ell}{X}\bigr)}}\bigr)
    &&\quad\text{(\autoref{app-rule:pC-fuse})}
  \\
  &\proves\expc{b}\sepand\Bigl(\ccomb{\mu}{v}{\ell\mapsto v\sepand
    \ccomb{\kernel(v)}{\vec{y}}{\bigl(\sure{X'=\vec{y}}\sepand\qsarray{\ell\Ptradd 1}{X'}\bigr)}}\Bigr)
    &&\quad\text{(array splitting, framing)}
  \\
  &\provesIff\expc{b}\sepand\Bigl(\ccomb{\mu}{v}{\bigl(\ell\mapsto v\sepand
    \distAs{X'}{\kernel(v)}\sepand\qsarray{\ell\Ptradd 1}{X'}\bigr)}\Bigr)
    &&\quad\text{(\autoref{lem:uniform-array-condition}, reverse)}
  \\
  &\proves\ccomb{\mu}{v}{\Bigl(\expc{c(v)}\sepand\ell\mapsto v\sepand
    \distAs{X'}{\kernel(v)}\sepand\qsarray{\ell\Ptradd 1}{X'}\Bigr)}
    &&\quad\text{(\rulename{credit-cond})}.
\end{alignedat}
\]

\section{Minor Corrections to the Rules of Instances}
\label{app:rule-repairs}

This section records minor corrections to rules of
\Lilac, \Bluebell, \pcOL, and \BaSL. For \Lilac, \Bluebell, and \pcOL,
we explain the missing conditions, give small counterexamples, and state
the repaired rules. 
For \BaSL, we use the repaired version supplied in the authors' correction
notes~\cite{basl-notes} and reproduce its revised definition and rules below.

\subsection{\BaSL: The Authors' Repaired Conditioning}
\label{app:basl-repair}

We use the repaired \BaSL{} conditioning modality given in the authors'
\href{https://shinghinho.com/papers/basl-notes.txt}{correction notes}~\cite{basl-notes}.

\textbf{Notation.} 
Let $(\salg,\mu)$ be a \BaSL{} resource over its fixed sample space
$\Omega=[0,1]^{\mathbb N}$. Here $\salg$ is a sub-$\sigma$-algebra of
the Borel events of $\Omega$, and $\mu$ is a nonzero $\sigma$-finite
measure on $\salg$; its total measure $\mu(\Omega)$ need not equal $1$.
Let $A$ be a standard Borel space and $\pi$ a $\sigma$-finite measure
on $A$. The measure $\pi$ is a parameter of the conditioning assertion.
We write $\aeall{\pi}{a}\Phi(a)$ when $\Phi(a)$ holds outside a set of
$\pi$-measure zero.

As in \BaSL's semantics~\cite[\S4.4]{basl}, $s$ assigns values to
deterministic variables, and $D(\omega)$ gives the values of random
variables at sample $\omega$. We write $X:\Omega\to A$ also for the
interpretation of the random expression $X$ under $s$ and $D$.
The notation $(s,D,(\salg,\mu))\models P$ says that $P$ holds with these
assignments and this resource. The assertion $\baslown{X}$ says that $X$
is measurable with respect to $\salg$.

The definition uses a \emph{Borel extension} $\mu'$ of $\mu$: a measure
on all Borel events of $\Omega$ that agrees with $\mu$ on $\salg$.
An \emph{$(X,\pi)$-disintegration} of $\mu'$ is a family
$(\mu'_a)_{a\in A}$ of conditional measures, where $a\mapsto\mu'_a(U)$
is measurable for each Borel event $U$, and
\[
\begin{gathered}
  \aeall{\pi}{a}\mu'_a\bigl(\Omega\setminus X^{-1}(\{a\})\bigr)=0,\\
  \mu'(U)=\int_A\mu'_a(U)\,\pi(\mathrm{d}a)
  \qquad\text{for every Borel event $U$.}
\end{gathered}
\]
The first condition concentrates $\mu'_a$ on the samples where $X=a$;
the second expresses $\mu'$ as the integral of the measures $\mu'_a$.
These measures need not have total measure $1$.

\textbf{Conditioning assertion.}
The assertion $\baslcond{x}{X}{\pi}{P}$ binds the deterministic variable
$x$ in $P$. Its semantics is
\[
\begin{aligned}
  &(s,D,(\salg,\mu))\models\baslcond{x}{X}{\pi}{P}
  \quad\Longleftrightarrow\\
  &\quad \pushforward{X}{\mu}\ll\pi
    \ \land\ (s,D,(\salg,\mu))\models\baslown{X}\\
  &\quad \land\ \text{for every Borel extension $\mu'$ of $\mu$ and every}\\
  &\qquad\text{$(X,\pi)$-disintegration $(\mu'_a)_{a\in A}$ of $\mu'$:}\\
  &\qquad \pi\bigl(\{a\mid\mu'_a(\Omega)=0\}\bigr)=0\\
  &\qquad \land\ \aeall{\pi}{a}
    \bigl(\mu'_a(\Omega)>0\ \Longrightarrow\
      (s[x\mapsto a],D,(\salg,\mu'_a|_{\salg}))\models P\bigr).
\end{aligned}
\]
Here $(\pushforward{X}{\mu})(U)=\mu(X^{-1}(U))$ is the pushforward
measure. For measures $\nu,\pi$, the notation $\nu\ll\pi$ means that
$\pi(U)=0$ implies $\nu(U)=0$ for every measurable $U$.
Both final conditions are required for each Borel extension $\mu'$ and
each of its $(X,\pi)$-disintegrations. In the last line,
$s[x\mapsto a]$ assigns $a$ to $x$, and $\mu'_a|_{\salg}$ denotes the
restriction of $\mu'_a$ to events in $\salg$. Thus $P$ is evaluated
with this value of $x$ and this conditional measure, keeping $D$ and
$\salg$ fixed.

\textbf{Internal Bayes rule.}
For a Borel measurable $f:A\to[0,\infty)$, define
$(f\cdot\pi)(U)\eqdef\int_U f(x)\,\pi(\mathrm{d}x)$.
The assertion $X\sim\nu$ means that $X$ is $\salg$-measurable and
$\pushforward{X}{\mu}=\nu$; $\basllikelihood{c}$ means
$\mu(\Omega)=c$. With this notation, the revised Theorem~4.11
of~\cite{basl} is
\[
  \inferruleleft[\rulename]{E-Bayes}{\pi\ll f\cdot\pi}{
    X\sim f\cdot\pi\ \provesIff\
    \baslcond{x}{X}{\pi}{\basllikelihood{f(x)}}
  }.
\]
The premise $\pi\ll f\cdot\pi$,
written $f\cdot\pi\gg\pi$ in the notes, is equivalent to $f(a)>0$ for
$\pi$-almost every $a$.

\begin{proof}
Suppose $\pi\ll f\cdot\pi$, and let $Z=\{a\mid f(a)=0\}$.
Since $(f\cdot\pi)(Z)=\int_Z f\,\mathrm{d}\pi=0$, absolute continuity
gives $\pi(Z)=0$. Thus $f>0$ $\pi$-almost everywhere.
Conversely, suppose $f>0$ $\pi$-almost everywhere, and let $U$ be
measurable with $(f\cdot\pi)(U)=\int_U f\,\mathrm{d}\pi=0$.
Since $f$ is nonnegative, this integral can vanish only if $f=0$
$\pi$-almost everywhere on $U$. Together with the positivity assumption,
this implies $\pi(U)=0$, proving $\pi\ll f\cdot\pi$.
\end{proof}
\subsection{\Bluebell: Strong Convexity of Almost-Sure Assertions}
\label{app:bluebell-sure-str-convex}

\textbf{Issue.}
The rule \rulename{sure-str-convex} in~\cite[Fig.~4]{bluebell} states
\[
  \bluebellcond{\mu}{v}{(K(v)\sepand\bluebellsure{E}{i})}
  \proves\bluebellsure{E}{i}\sepand\bluebellcond{\mu}{v}{K(v)}.
\]
Here $\bluebellsure{E}{i}$ says that the Boolean expression $E$ holds
almost surely at program index $i$, and $E$ does not depend on $v$.
The rule moves this assertion outside conditioning while retaining its
separation from $K$. In each branch, however, the separating conjunction
can allocate a different amount of permission to the almost-sure assertion.
Positive amounts in every branch need not leave any fixed positive amount
available outside conditioning.

\textbf{Counterexample.}
Consider one program index and one natural-number-valued program variable
$x$. For $n\geq1$, put
\[
  \mu(n)=2^{-n},\qquad \epsilon_n=\frac1{n+1},\qquad q_n=1-\epsilon_n.
\]
Let $K(n)$ require $x=n$ almost surely and permission at least $q_n$ on
$x$, and take $E$ to be $x\ne0$. In branch $n$, the point distribution
at $x=n$ with permission $1$ splits into a resource satisfying $K(n)$
with permission $q_n$ and one satisfying $\bluebellsure{E}{i}$ with
permission $\epsilon_n$. Their probability spaces compose because both
are concentrated at the same single value. The branches share the full
event $\sigma$-algebra and total permission $1$, so their mixture satisfies
the premise.
In the conclusion, the resource satisfying
$\bluebellcond{\mu}{n}{K(n)}$ needs permission at least
$\sup_{n\geq1}q_n=1$. The separate assertion $\bluebellsure{E}{i}$
needs strictly positive permission on $x$. Their sum would exceed $1$,
so the conclusion cannot hold.

\textbf{Repair.}
Require $K(v)$ to remain true when its permissions at index $i$ are halved.
For a valid resource $r$, let $\bluebellhalve{i}{r}$ have the same
probability spaces as $r$, half of $r$'s permission on every program
variable at index $i$, and unchanged permissions at every other index.
Define
\[
  \bluebellhalfclosed{P}{i}\quad\Longleftrightarrow\quad
  \forall\text{ valid }r.\;
    r\models P\ \Longrightarrow\ \bluebellhalve{i}{r}\models P.
\]
Halving preserves validity: it decreases permissions without changing
which variables have positive permission. The repaired rule is
\[
  \inferrule{\forall v\in\supp(\mu).\;\bluebellhalfclosed{K(v)}{i}}{
    \bluebellcond{\mu}{v}{(K(v)\sepand\bluebellsure{E}{i})}
    \proves\bluebellsure{E}{i}\sepand\bluebellcond{\mu}{v}{K(v)}
  }.
\]
The condition holds for almost-sure assertions, whose truth depends on
the probability spaces. It excludes the quantitative permission demands
in the counterexample. To prove the rule, give the conditioned resource
half of the common branch permissions at index $i$ and all permissions
at other indices. The premise on $K$ ensures that every $K(v)$ still
holds. The remaining half at $i$ supports a separate probability space
that records only a common measure-one event on which $E$ holds.

\subsection{\Lilac: Products of Independent Random Variables}
\label{app:lilac-indep-prod}

\textbf{Issue.}
\rulename{Indep-Prod} in~\cite[\S1.1]{lilac} states
\[
  \lilacown{X}\sepand\lilacown{Y}
  \proves \lilacexpect{XY}=\lilacexpect{X}\lilacexpect{Y}.
\]
Separate ownership ensures independence and measurability, but does not
ensure that expectations exist for random variables that can take both
positive and negative values. Their expectation is the expectation of the
positive part minus that of the negative part; this difference is undefined
if both are infinite. Requiring integrability, that is, a finite expected
absolute value, rules out this case.

\textbf{Counterexample (not mechanized).}
Let $N$ take values $n\geq 1$ with probability $2^{-n}$, and let
$\varepsilon$ be an independent uniform sign in $\{-1,1\}$.
Set $X=\varepsilon 2^N$ and $Y=1$. The constant $Y$ can be owned
separately from $X$, so the premise holds. However, the positive and negative
parts of $X$ both have infinite expectation:
\[
  \lilacexpect{\max(X,0)}
  =\lilacexpect{\max(-X,0)}
  =\frac12\sum_{n\geq 1}2^{-n}2^n=\infty.
\]
Thus calculating $\lilacexpect{X}$ or $\lilacexpect{XY}$ would require
subtracting $\infty$ from $\infty$, so neither expectation is defined.

\textbf{Repair.}
For real-valued variables, require finite absolute expectations.
Write $\lilacrealexpect{X}{a}$ for ownership of $X$ together with
$\lilacexpect{|X|}<\infty$ and $\lilacexpect{X}=a$. Our instance derives
\[
  (\lilacrealexpect{X}{a})\sepand(\lilacrealexpect{Y}{b})
  \proves \lilacrealexpect{XY}{ab}.
\]
The conclusion also records integrability of the product.
Alternatively, for $X,Y:\Omega\to[0,\infty]$, our instance derives
\[
  (\lilacexpect{X}=a)\sepand(\lilacexpect{Y}=b)
  \proves \lilacexpect{XY}=ab
  \qquad(a,b\in[0,\infty]).
\]
Here expectations are nonnegative extended integrals, with $0\cdot\infty=0$;
no integrability premise is needed.

\subsection{\Lilac: Total Expectation}
\label{app:lilac-total-expectation}

\textbf{Issue.}
\rulename{C-Total-Expectation} in~\cite[Fig.~9]{lilac} states
\[
  \bigl(\lilaccond{x}{X}{(\lilacexpect{E}=e(x))}\bigr)
  \land\lilacexpect{e(X)}=v
  \proves\lilacexpect{E}=v.
\]
If $E$ can take both positive and negative values, a finite expectation
in each conditional branch does not ensure that $\lilacexpect{E}$ exists
before conditioning. For example, each branch can give equal probability
to a large positive value and its negative, so every branch has mean zero.
These zero means give no bound on the expected absolute value across branches.

\textbf{Counterexample (not mechanized).}
Take $N$ and $\varepsilon$ as above, and set $X=N$, $E=\varepsilon 2^N$,
and $e(n)=0$. Conditional on $N=n$, the variable $E$ is uniform on
$\{-2^n,2^n\}$, so its expectation is $0$. Also,
$\lilacexpect{e(N)}=0$. Both premises hold, even with ownership of $N$,
but $\lilacexpect{E}$ is undefined because both its positive and negative
parts have infinite expectation.

\textbf{Repair.}
Our mechanized repair uses nonnegative extended expectations. For measurable
$e:A\to[0,\infty]$ and $E:\Omega\to[0,\infty]$, it derives
\[
  \bigl(\lilacowncond{x}{X}{(\lilacexpect{E}=e(x))}\bigr)
  \land\lilacexpect{e(X)}=v
  \proves\lilacexpect{E}=v
  \qquad(v\in[0,\infty]).
\]
The modality is \Lilac's ownership conditioning,
$\lilacowncond{x}{X}{P}\eqdef\lilacown{X}\land\lilaccond{x}{X}{P}$,
as in our instance. The ordinary conjunction is intentional: both premises
refer to the same owned $X$. Nonnegativity permits exchanging the integrals
without an integrability assumption.

\subsection{\pcOL: Almost-Sure Separation}
\label{app:pcol-sure-sep}

\textbf{Issue.}
The strong-separation instance of \rulename{sure-sep}
in~\cite[Fig.~4]{pcol} states
\[
  \pcolsure{P\sepand Q}
  \provesIff\pcolsure{P}\sepand\pcolsure{Q}.
\]
On the left, each memory may choose its own split witnessing $P\sepand Q$.
On the right, the probability-space resources must use fixed disjoint
variable domains. An outcome-dependent memory split need not give such
a resource split.

\textbf{Counterexample (not mechanized).}
Let distinct program variables $x,y$ have joint values $(0,1)$ and $(1,0)$,
each with probability $1/2$, and put
\[
  P\eqdef(\pcolpoints{x}{0})\lor(\pcolpoints{y}{0}),
  \qquad
  Q\eqdef(\pcolpoints{x}{1})\lor(\pcolpoints{y}{1}).
\]
Every outcome satisfies $P\sepand Q$: give the variable containing $0$
to $P$ and the variable containing $1$ to $Q$. Thus
$\pcolsure{P\sepand Q}$ holds. Neither predicate holds on the empty
memory. If we retain only $x$, then $P$ reduces to $\pcolpoints{x}{0}$ and $Q$
to $\pcolpoints{x}{1}$, each holding with probability $1/2$. Retaining only $y$
gives the same probabilities. Consequently, each almost-sure assertion
requires both variables;
their resources cannot have disjoint domains. Hence
$\pcolsure{P}\sepand\pcolsure{Q}$ does not hold.

\textbf{Repair.}
Require $P$ and $Q$ to depend on fixed disjoint finite sets of variables.
Write $\pcollocal{P}{S}$ when
$P(m)\Leftrightarrow P(m|_S)$ for every memory $m$, and
$\pcolupclosed{P}$ when $P$ is preserved by memory extension.
Our instance derives
\[
  \inferrule{
    \pcolupclosed{P}\quad\pcolupclosed{Q}\\
    \pcollocal{P}{S}\quad\pcollocal{Q}{T}\quad S\cap T=\varnothing
  }{
    \pcolsure{P\sepand Q}\provesIff
    \pcolsure{P}\sepand\pcolsure{Q}
  }.
\]
The fixed sets give a uniform split across outcomes. Each factor can retain
just the probability-one information needed by its predicate.
Only the left-to-right direction needs these additional premises;
for arbitrary memory predicates $P,Q$, our instance derives
\[
  \pcolsure{P}\sepand\pcolsure{Q}
  \proves\pcolsure{P\sepand Q}.
\]

\subsection{\pcOL: Strong Convexity of Precise Assertions}
\label{app:pcol-strong-convexity}

\textbf{Issue.}
The extraction rule in~\cite[Fig.~4, position~(4,1)]{pcol}, called
\rulename{$\pcoloutcome$-extract} here, states
\[
  \inferrule{X\notin\freevars(\psi)\quad\pcolprecise{\psi}}{
    \pcolprob{X}{\mu}{(\varphi\sepand\psi)}
    \proves(\pcolprob{X}{\mu}{\varphi})\sepand\psi
  }.
\]
Precision means that $\psi$ has a least probability-space model.
The outcome conjunction additionally requires disjoint branch sample
spaces. Removing the resource for $\psi$ can remove the program variables
that distinguished these branches. The remaining spaces may then overlap,
preventing them from forming an outcome conjunction.

\textbf{Mechanized counterexample.}
Let $x$ be the only program variable, with Boolean values $0$ and $1$,
each with probability $1/2$. Let $a$ be the probability space whose
sample space is all memories on $\{x\}$ and whose event $\sigma$-algebra
is trivial. Take
\[
  \varphi\eqdef\ownM{\munit},\qquad
  \psi\eqdef\ownM{a},\qquad
  \mu=\Ber{1/2}.
\]
The assertion $\psi$ owns $x$ without observing its value and is precise
by construction. The assertion $\varphi$ owns the unit probability space
on the empty memory. Conditioning on the value of $x$ gives two disjoint
singleton branches, each satisfying $\varphi\sepand\psi$.
After separating out $\psi$, the remaining resource has empty variable
domain. Its only possible memory is the empty memory, so two nonempty
branch sample spaces cannot be disjoint. Hence
$\pcolprob{X}{\Ber{1/2}}{\varphi}$ cannot hold on the remaining resource.
The mechanization proves both that the premise holds and that the
conclusion fails on this concrete resource.

\textbf{Repair.}
Require the assertion remaining inside the outcome conjunction to retain
a random variable recording the branch index. A precise assertion-level
condition is that there is a fixed partial memory expression $e$, independent
of the logical variable $X$, whose defined value is preserved by memory
extension. Write $e=X$ when $e$ is defined and equals $X$.
For every $X\in\supp(\mu)$, require
$\varphi\proves\pcolsure{e=X}$.
The repaired rule is
\[
  \inferrule{
    \pcolprecise{\psi}\quad X\notin\freevars(\psi,e)\\
    \forall X\in\supp(\mu).\;\varphi\proves\pcolsure{e=X}
  }{
    \pcolprob{X}{\mu}{(\varphi\sepand\psi)}
    \proves(\pcolprob{X}{\mu}{\varphi})\sepand\psi
  }.
\]
The equality $e=X$ belongs to the remaining assertion $\varphi$.
Consequently, branch $a$ can be restricted to memories with $e=a$;
these sets are disjoint for distinct $a$. The theorem is proved directly
in the model, separately from the generic derived-rule interface.

  \fi

\end{document}